\documentclass[aps,prl,reprint,superscriptaddress,longbibliography,floatfix]{revtex4-2}
\usepackage{amsmath,amssymb,graphicx,xcolor,hyperref}
\hypersetup{hidelinks}

\newcommand{\E}{\mathbb E}
\newcommand{\Pp}{\mathbb P}
\newcommand{\Var}{\operatorname{Var}}
\newcommand{\dd}{\mathrm d}
\newcommand{\dep}{\operatorname{dep}}
\begin{document}
\title{Diverging Fluctuations without Critical Slowing Down\\ in Self-Exciting Systems}
\author{D. Sornette}
\affiliation{Institute of Risk Analysis, Prediction and Management (Risks-X), Southern University of Science and Technology, Shenzhen, China}
\date{21 December 2026}
\begin{abstract}
Large fluctuations, near-total endogeneity and branching ratios estimated close to one are usually interpreted as signatures of criticality in self-exciting systems. We show that all three arise far from instability when fertile events also produce observable offspring that end their branches. In this sterile-offspring Hawkes process, the Hawkes branching ratio splits into direct productivity $n$, reproductive ratio $r$ and endogenous fraction $q$. As $n$ grows at fixed $r<1$, count fluctuations diverge and both $q$ and maximum-likelihood branching ratios approach unity, while correlation time and normalized response stay fixed: fluctuations decouple from critical slowing down. The violation of the fluctuation--response bound $F_\infty\geq\mathcal A^2$ between Fano factor and activity gain, obeyed by ordinary Hawkes processes, is set by the non-normality of the offspring matrix and identifies $n$ and $r$ without genealogies, with implications for epidemics, neuronal avalanches, cell lineages, social contagion, finance and seismology.
\end{abstract}
\maketitle

\textit{Introduction.} The theory of critical phenomena has profoundly shaped our
understanding of collective behavior in physical, biological,
and social systems, linking large fluctuations, enhanced
susceptibility, long-range correlations, and scale invariance
to the vicinity of phase transitions
\cite{sornette2006,sethna2001,munoz2018}.
Drawing on concepts from critical phenomena, researchers have
interpreted many abrupt regime shifts in ecosystems, climate
dynamics, and societies as transitions triggered by crossing
dynamical stability thresholds \cite{scheffer2012}.
As a system approaches such a threshold, its local stability
can progressively weaken, leading to critical slowing down
and enhanced fluctuations that serve as potential early-warning
signals \cite{scheffer2009}.

The prevalence of apparent critical behavior across diverse
systems contrasts with the parameter tuning required to reach
conventional critical points. Self-organized criticality
\cite{bak} offered a resolution, whose generality has
subsequently been qualified by constraints on driving,
dissipation, conservation, and empirical validation
\cite{sornette1995,watkins2016,buendia2020}.
A complementary perspective is that signatures of criticality
can emerge far from spectral instability. Pioneering studies
of hydrodynamic stability demonstrated that nonorthogonal
eigenmodes can generate large transient amplification and
sustain strong fluctuations despite spectral damping
\cite{trefethen1993,farrell1993,trefethenembreE2005},
with implications for ecological resilience, complex networks,
pseudobifurcations, and apparent phase transitions
\cite{asllani2018,pseudobif,phase}.
In self-exciting systems, transient supercritical episodes
provide another mechanism for apparent criticality when
interpreted within a stationary framework \cite{transient}.
There, the corresponding signature is a branching ratio
close to unity, reported for instance in calibrations to
high-frequency financial data \cite{hardiman2013}
and disputed on statistical grounds \cite{filimonov2012,filimonov2015,wheatley2019}.

Here, we identify a mechanism that produces these
signatures in self-exciting systems at a fixed distance from
instability: the prolific production of sterile offspring.
Fertile events generate both
a continuing reproductive genealogy and terminal responses,
which contribute to observable activity while ending their
branches. A modest reproductive genealogy can therefore support
a large observable cascade. In the resulting sterile-offspring
Hawkes (SO-Hawkes) model, the Hawkes branching ratio splits into
direct productivity $n$, reproductive ratio $r$, and endogenous
fraction $q$. As $n$ grows at fixed $r$, fluctuations diverge,
$q\to1$, and ordinary Hawkes models fitted by maximum likelihood
report near-critical branching ratios, yet correlation time and
normalized response remain those of a strongly stable system: the
variance and autocorrelation early-warning indicators
\cite{scheffer2009} decouple. The violation of the
fluctuation--response bound $F_\infty\geq\mathcal A^2$
[Eq.~(\ref{ineq})] between the long-window Fano factor $F_\infty$
and the mean activity gain $\mathcal A$, which ordinary Hawkes
processes obey, identifies the mechanism without genealogies,
and rare compound-Poisson bursts replace the
diffusive limits of nearly unstable Hawkes processes
\cite{jaisson,rough}.

Sterile offspring arise naturally whenever producing a response
and propagating it further require different conditions.
Documented cases (Supplemental Material, Sec.~S10) include
dead-end hosts of West Nile virus \cite{bunning2002}, the 71\% of traced SARS-CoV-2 index
cases that infected none of their contacts
\cite{laxminarayan2020}, non-infectious virions, whose ratio
to infectious ones ranges from below 10 to millions
\cite{klasse2015}, post-mitotic daughters of progenitor
cells \cite{clayton2007}, non-reproducing workers of insect
colonies \cite{wenseleers2006}, captured or leaking neutrons in
fission chains, whose statistics reactor-noise methods infer
from count fluctuations \cite{feynman1956}, and online
cascades, most of which end within one step of their seed
\cite{goel2012}. In finance and seismology, terminal responses
remain hypotheses: price reactions can absorb information
\cite{wehrli}, and aftershocks in volumes with few receptive faults
would trigger little, giving intense but rapidly decaying sequences
\cite{dascher}.
Assigning positive triggering capacity to every event, as in
the standard Hawkes model \cite{hawkes,hawkes_oakes}, is thus a
restrictive idealization whose validity requires justification for
each system and observation scale.
\textit{Model and the three branching ratios.} Fertile Poisson immigrants enter at rate $\mu$. Sterile immigrants constitute an independent Poisson component superimposed on the cascade process and can therefore be treated separately; we concentrate on sterile offspring, whose genealogical correlations generate collective amplification. A fertile event with productivity $K=nW$, where $W>0$ is an independent mark with $\E[W]=1$, produces daughters as a Poisson process of age-dependent rate $K g(t)$. The common causal delay density $g$ integrates to unity. Each daughter independently is born sterile with probability $\eta$, or fertile with probability $1-\eta$. Both types remain observable, and sterile events have zero productivity. This sterile-offspring Hawkes (SO-Hawkes) process belongs to the established multitype and random-fertility Hawkes framework \cite{hawkes,hawkes_oakes,bremaud}; our focus is its singular productivity regime and its observable signatures. Define
\begin{equation}
r=(1-\eta)n,\quad s=\eta n,\quad S=1+s.
\label{defs}
\end{equation}
The mean offspring matrix, with parent types labeling rows, is
\begin{equation}
M=\begin{pmatrix}r&s\\0&0\end{pmatrix},\qquad
\rho(M)=r,\quad \|M\|_2=\sqrt{r^2+s^2}.
\label{matrix}
\end{equation}
Here $\rho(M)$ denotes the spectral radius, and $\|M\|_2$ is the spectral norm, equal to the largest singular value.
As for any multitype branching process with Poisson
immigration \cite{harris1963,hawkes_oakes}, a stationary
SO-Hawkes process with finite mean intensity exists if and only
if $\rho(M)=r<1$ (Supplemental Material, Sec.~S1).
Every event belongs to exactly one cluster, formed by a
fertile immigrant and all its descendants. Clusters are i.i.d.\ and
start at rate $\mu$, so the mean intensity $\bar\lambda$, the
expected number of events per unit time, is $\mu$ times the mean
cluster size $\E[C]$. Starting from
a fertile immigrant, the expected numbers of fertile and observable
descendants in generation $j\geq1$ are $r^j$ and $nr^{j-1}$; summing
over generations, including the immigrant, gives
\begin{equation}
\mathcal A=\E[C]=\frac{S}{1-r}=1+\frac{n}{1-r},
\qquad \bar\lambda=\mu\mathcal A.
\label{mean}
\end{equation}
The activity gain $\mathcal A=\bar\lambda/\mu$ is thus the
mean cluster size.
Stationarity in law with infinite mean intensity at $r=1$,
under appropriate conditions, constitutes a separate
regime \cite{critical}.

For $n>1$, stationarity holds whenever $\eta>1-1/n$,
allowing arbitrarily large direct amplification at fixed
$r<1$. The identity $M^j=r^{j-1}M$ for $j\geq 1$
makes SO-Hawkes a minimal branching realization of
transient nonnormal amplification
\cite{trefethen1993,farrell1993,pseudobif,phase}: the excess
of the gain over its spectral value is
$\mathcal A[1-\rho(M)]=S=1+\dep(M)$, where
$\dep(M)=(\|M\|_F^2-\sum_i|\lambda_i|^2)^{1/2}=s$ is Henrici's
departure from normality \cite{henrici1962} in the
event-counting basis.

The observable endogenous fraction is
\begin{equation}
q=1-\frac{\mu}{\bar\lambda}
=\frac{n}{S}=1-\frac{1-r}{S}.
\label{q}
\end{equation}
Conventional  Hawkes processes identify three
quantities that SO-Hawkes separates: direct productivity
$n$, reproductive branching ratio $r$, and endogenous
fraction $q$. Consider the high-productivity limit
\begin{equation}
n\to\infty,\qquad \eta=1-r/n \to 1,\qquad 0<r<1
\text{ fixed}.
\label{limit}
\end{equation}
This yields $\mathcal A\sim n/(1-r)$ and
$1-q\sim(1-r)/n$. The endogenous fraction thus approaches
unity, a hallmark of criticality in conventional Hawkes
processes, while the distance $1-r$ to reproductive
instability remains fixed. For instance, at $r=0.5$
and $n=1000$, $99.95\%$ of all events are endogenous,
even though the expected fertile population halves
with each successive generation.
At $r=0$, SO-Hawkes reduces to a Neyman--Scott cluster
process \cite{neyman1958} without self-excitation; for $0<r<1$,
fertile daughters keep the full Hawkes cascade, with $n$ and $1-r$
independent controls. Sterile immigrants at rate $\mu_S$
give $q=1-(\mu+\mu_S)/(\mu\mathcal A+\mu_S)$, so near-total
endogeneity, $q\to1$ along Eq.~(\ref{limit}), requires
$\mu_S\ll\mu\mathcal A$: exogenous events must be preferentially
fertile. Immigrants sterile with the offspring probability $\eta$
would instead give $q=r$ exactly (Sec.~S1).

\textit{Apparent branching ratios.} In ordinary Hawkes
processes $n=r=q$, and every estimator of the branching ratio
returns the same number. Sterile offspring split them into a
hierarchy (Supplemental Material, Fig.~S3). Mean-based estimators return
$q$, which is also the mean number of direct offspring per event,
$n/S$. Matching the long-window Fano factor $F_\infty$
[Eq.~(\ref{fano})] or the count spectrum to an ordinary Hawkes
model gives $1-q_F=F_\infty^{-1/2}\simeq(1-r)/\sqrt{nm_2}$, and any
cumulant of order $k\geq2$ likewise gives $n^{-1/2}$ (Sec.~S8).
The relaxation rate depends on $r$ alone
[Eq.~(\ref{norm})]. At fixed $r$,
\begin{equation}
1-q\propto n^{-1},\qquad 1-q_F\propto n^{-1/2},\qquad 1-r=\text{const}.
\label{hierarchy}
\end{equation}
Maximum-likelihood estimation (MLE), the standard practice, also
returns near-critical values. At the MLE of any Hawkes model with
a free amplitude, the compensator equals the observed count, so
$1-\hat n=\hat\mu/\bar\lambda$, and $\hat n\to1$ unless the fit
labels a finite fraction of burst events as Poisson immigrants. On
simulated SO-Hawkes catalogues with $r=0.5$ (End Matter), ordinary
Hawkes MLEs return $\hat n=0.871$, $0.933$, $0.965$, $0.991$ for
$n=5$, $10$, $20$, $100$ with exponential kernels
($1-\hat n\propto n^{-0.90}$), and $0.770$, $0.838$, $0.897$,
$0.969$ with Omori kernels, for a process whose fertile population
halves at each generation.

\begin{figure}[t!]
\includegraphics[width=\columnwidth]{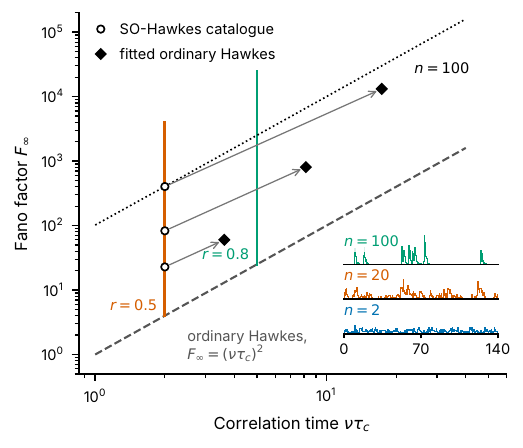}
\caption{Fluctuations without critical slowing down. Fano factor $F_\infty$ [Eq.~(\ref{fano}), $W=1$] versus correlation time $\tau_c=1/[\nu(1-r)]$ for exponential delays $g(t)=\nu e^{-\nu t}$. Dashed: ordinary unmarked Hawkes, $F_\infty=(\nu\tau_c)^2$. Solid: SO-Hawkes at $r=0.5$ and $0.8$ for $r\le n\le10^3$; dotted: $n=100$ as $r$ varies. Circles: simulated SO-Hawkes catalogues ($r=0.5$; $n=5,20,100$); arrows point to the ordinary exponential Hawkes models fitted to them by MLE (diamonds), at their implied $\tau_c=1/[\hat\beta(1-\hat n)]$ and $F_\infty=(1-\hat n)^{-2}$. Inset: simulated event rates (counts per bin of width $0.5$) for $n=2,20,100$ at $r=0.35$ and fixed mean rate $\bar\lambda=15$ per mean direct delay, on a common vertical scale; time in mean direct delays. Fig.~S3 of the Supplemental Material adds the apparent branching ratios.}
\label{fig:regime}
\end{figure}

\textit{Fluctuations without critical slowing down.} Near-total endogeneity also produces large fluctuations without approaching criticality.
Let $N_T$ count events in a stationary interval of length $T$, and $m_2=\E[W^2]=1+\Var(W)<\infty$. The long-window Fano factor, unity for Poisson activity, is
\begin{equation}
F_\infty=\lim_{T\to\infty}\frac{\Var(N_T)}{\E[N_T]}
=\frac{\E[C^2]}{\E[C]}
=1+\frac{2q}{1-r}+\frac{qnm_2}{(1-r)^2}.
\label{fano}
\end{equation}
End Matter (Cluster moments and spectrum) derives Eq.~(\ref{fano}) by counting ancestor--descendant pairs (second term) and pairs in distinct branches of a common fertile ancestor (third term). A prolific parent generates order $n^2$ ordered pairs of daughters, predominantly sterile, while the mean count grows as $n$. Thus, along Eq.~(\ref{limit}), $q\to1$, the ancestral term stays finite, and the collateral term dominates, yielding $F_\infty\sim nm_2/(1-r)^2$.

The new factor $nm_2$ multiplies the usual critical amplification $(1-r)^{-2}$: ordinary deterministic-productivity Hawkes at the same $r$ has finite $F_\infty^{\rm H}=(1-r)^{-2}$, while SO-Hawkes fluctuations diverge at fixed $r$ for $n \to +\infty$. Conversely, ordinary Hawkes matched to the activity gain $\mathcal A$ [Eq.~(\ref{mean})] has branching ratio $q$ and $F_\infty^{\rm H}=\mathcal A^2\sim n^2/(1-r)^2$.
Endogeneity alone thus gives a misleading estimate of fluctuations. At fixed mean activity, increasing $n$ requires fewer immigrants [Eq.~(\ref{mean})], producing the increasingly intermittent bursts in the inset of Fig.~\ref{fig:regime}.

Critical slowing down provides a second diagnostic, the rate at which a high-gain system absorbs an external impulse.
A fertile immigrant produces generation $j$ with mean size $nr^{j-1}$ and delay density $g^{*j}$, the $j$-fold convolution of $g$. Writing $a(\omega)=\int_0^\infty e^{-i\omega t}g(t)\,\dd t$, the Fourier transform of the mean impulse response, including the immigrant, is
\begin{equation}
U(\omega)=1+\frac{na(\omega)}{1-ra(\omega)}.
\label{U}
\end{equation}
This transfer function maps immigrant-rate modulations to the mean total rate (End Matter, Cluster moments and spectrum), with $U(0)=\mathcal A$ [Eq.~(\ref{mean})]. The normalized descendant response,
\begin{equation}
\frac{U(\omega)-1}{U(0)-1}=\frac{(1-r)\,a(\omega)}{1-r\,a(\omega)},
\label{norm}
\end{equation}
is independent of $n$: $n$ sets the amplitude of the response, $r$ its temporal shape.
For exponential delays $g(t)=\nu e^{-\nu t}$, the mean descendant rate is $n\nu e^{-\nu(1-r)t}$, with relaxation time $1/[\nu(1-r)]$. For long-memory kernels, $r$ controls the familiar dressed-response crossover \cite{helm} (Supplemental Material, Sec.~S5).

Spontaneous fluctuations show the same separation without
external forcing. For exponential delays, the excess count
spectrum [Eq.~(\ref{fr})] is a Lorentzian of width $\nu(1-r)$ for
all $n$ and $m_2$, so the correlation time $\tau_c=1/[\nu(1-r)]$ is
independent of $n$; for general kernels, the normalized excess
spectrum tends to the $n$-independent shape
$(1-r)^2|a|^2/|1-ra|^2$ (Sec.~S5). Ordinary unmarked Hawkes with
the same kernel locks fluctuations to slowing down,
$F_\infty=(\nu\tau_c)^2$, whereas Eq.~(\ref{fano}) gives
\begin{equation}
F_\infty=(\nu\tau_c)^2\left[(1-r)^2+2q(1-r)+qnm_2\right].
\label{Ftau}
\end{equation}
In the $(\tau_c,F_\infty)$ plane, $r$ moves the system along lines
of slope 2, as in conventional approaches to criticality, while $n$
moves it vertically [Fig.~\ref{fig:regime}]: rising variance
without rising correlation time signals sterile production, not
instability. Ordinary Hawkes fits misread this geometry: at
$n=100$, the exponential MLE implies a correlation time $8.7$ times
too long and $F_\infty=(1-\hat n)^{-2}\approx1.3\times10^4$ instead
of $403$; for $n\geq5$, Omori fits overestimate the crossover time
by factors of 10 to 130 (Sec.~S8). Comparing empirical $F_\infty$
and $\tau_c$ with those implied by a fit thus tests the mechanism
from spontaneous data alone.

\begin{figure}[tb]
\includegraphics[width=\columnwidth]{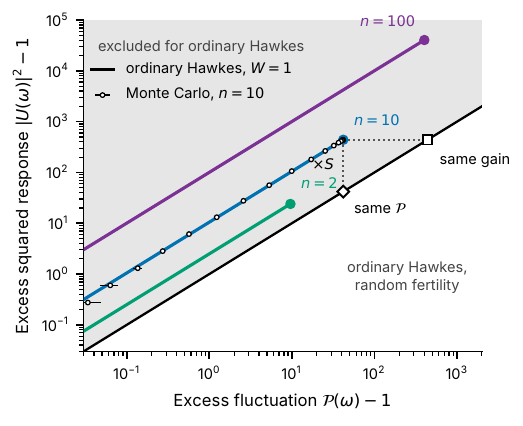}
\caption{Fluctuation--response plane: excess squared response $|U(\omega)|^2-1$
[Eq.~(\ref{U})] against excess count spectrum $\mathcal P(\omega)-1$
[Eq.~(\ref{fr})], each curve traced by the angular frequency $\omega$; filled
circles mark $\omega=0$, i.e., $(F_\infty-1,\mathcal A^2-1)$. Since
$\mathcal P-|U|^2=(m_2-1)|U-1|^2$, ordinary Hawkes processes, for any kernel and
branching ratio, lie on the diagonal if their fertility is deterministic ($W=1$)
and below it if it is random ($m_2>1$); the shaded region $\mathcal P<|U|^2$,
which at $\omega=0$ violates Eq.~(\ref{ineq}), is closed to them. Colored lines:
SO-Hawkes with $W=1$, $r=0.5$ and exponential delays, on $|U|^2-1=S(\mathcal P-1)$.
Open circles: Monte Carlo estimates of $\mathcal P-1$ for $n=10$ from 40,000
simulated clusters (bars: two standard errors). Open square and diamond:
$\omega=0$ points of ordinary Hawkes with the same gain and with the same
spectrum, respectively, as SO-Hawkes with $n=10$; the dotted legs span a factor
$S=10.5$.}
\label{fig:response}
\end{figure}

This separation suggests a test using spontaneous fluctuations and the response to controlled or independently identified external forcing. Let $S_N(\omega)$ be the continuous Bartlett count spectrum, with the stationary mean peak removed, and $\mathcal P(\omega)=S_N(\omega)/\bar\lambda$ its normalization by the Poisson shot-noise level. The same cluster decomposition yields (End Matter, Cluster moments and spectrum)
\begin{equation}
\mathcal P(\omega)-1=
\frac{2\operatorname{Re}(U-1)+m_2|U-1|^2}{S}.
\label{fr}
\end{equation}
At $\omega=0$, this recovers Eq.~(\ref{fano}). For $W=1$, Eq.~(\ref{fr}) reduces to $\mathcal P-1=(|U|^2-1)/S$, whereas ordinary unmarked Hawkes satisfies $\mathcal P_{\rm H}=|U_{\rm H}|^2$ \cite{hawkes}.
For any Hawkes process whose immigrants and offspring share
one i.i.d.\ fertility law, the same decomposition gives
$\mathcal P-|U|^2=(m_2-1)|U-1|^2\geq0$ (End Matter). At
$\omega=0$, where $\mathcal P=F_\infty$ and $U=\mathcal A$, this is
the fluctuation--response bound
\begin{equation}
F_\infty\geq\mathcal A^2.
\label{ineq}
\end{equation}
Spontaneous fluctuations, measured by the Fano factor, are thus
at least the square of the mean response to an exogenous event. SO-Hawkes violates
this bound whenever
$S(\mathcal A+1)>2+m_2(\mathcal A-1)$, roughly $S>m_2$, and always
for $W=1$: since immigrants sharing the offspring law restore
$q=r$, a violation is a kernel-independent signature of
preferentially fertile exogenous events. For $W=1$, the violation
factor is frequency independent,
$(|U|^2-1)/(\mathcal P-1)=S=1+\dep(M)$ [Fig.~\ref{fig:response}],
making the non-normality of $M$ measurable.
At zero frequency, the relation identifies both controls of apparent criticality for $W=1$ and $n>0$,
\begin{equation}
S=\frac{\mathcal A^2-1}{F_\infty-1},\quad
r=1-\frac{S}{\mathcal A},\quad n=S-1+r.
\label{identify}
\end{equation}
Independent gain and Fano-factor measurements [Eqs.~(\ref{mean}) and (\ref{fano})] thus recover $r$, $n$, and $\eta=1-r/n$ without observing genealogies. Spontaneous fluctuations alone do not suffice: for exponential memory, ordinary Hawkes with branching ratio $q_F$ and an adjusted kernel rate reproduces the SO-Hawkes spectrum exactly, but not its response (Fig.~\ref{fig:response}; Sec.~S5, which also treats unknown $m_2$).

\textit{Macroscopic avalanches.} The diverging fluctuations are carried by rare clusters of size of order $n$. At fixed $r$, the fertile tree $\mathcal T_F$, formed by an immigrant and its fertile descendants, does not depend on $n$, and the cluster size satisfies $C_n/n\to X=\sum_{i\in\mathcal T_F}W_i$ in probability (Sec.~S3). For $W=1$, $X$ is Borel distributed, so the cluster-size distribution is that of ordinary Hawkes with branching ratio $r$, dilated by $n$: its $k^{-3/2}$ range is cut off exponentially at $C_*\simeq n/(r-1-\ln r)$, and the squared coefficient of variation of $C_n$ tends to $r/(1-r)$, against $n/(1-r)$ for ordinary Hawkes with the same gain. At fixed mean activity, immigrants become rare ($\mu\propto1/n$), and the rescaled count $N((0,nt])/n$ converges to a compound-Poisson process of rate $\bar\lambda(1-r)$ with jumps distributed as $X$ (Sec.~S3): rare macroscopic bursts (inset of Fig.~\ref{fig:regime}) replace the diffusive limits of nearly unstable Hawkes processes \cite{jaisson,rough}. Avalanche durations likewise grow with $n$ at fixed relaxation time (Sec.~S9).

\textit{Applications and tests.}
In finance, near-critical branching ratios reported for
high-frequency price changes
\cite{filimonov2012,hardiman2013,filimonov2015,wheatley2019} may
measure $q$ or $q_F$ rather than $r$ [Eq.~(\ref{hierarchy})]. Excess
volatility \cite{wehrli} gives a quantitative example: for
independent centered increments of variance $\sigma^2$, the
variance per unit time is $\sigma^2\bar\lambda$, against
$\sigma^2\mu$ for exogenous events alone, a ratio $\mathcal A$.
A variance gain of 5, comparable to that reported for equity
futures \cite{wehrli}, is reproduced either by ordinary Hawkes
with $r=0.8$, or by SO-Hawkes with $r=0.2$, $n=3.2$, and
$\eta=0.9375$. For identical exponential kernels, the latter
relaxes four times faster and has $F_\infty=7$ rather than 25,
violating Eq.~(\ref{ineq}). The fraction of price changes with at
least one direct offspring, $(1-\E[e^{-nW}])/S$, vanishes as $1/n$
along Eq.~(\ref{limit}) while the endogenous share of volatility
tends to one: large excess volatility can coexist with rapid
information absorption and strong reproductive stability. Joint
measurements of exogenous rates, $F_\infty$ and $\tau_c$
[Eqs.~(\ref{Ftau}) and (\ref{ineq})] can thus separate intense but
rapidly attenuating reactions from destabilizing cascades, with
implications for flash crashes (Secs.~S5--S7).

In seismology, a known fertile earthquake of productivity $K$
produces, relative to an ETAS model \cite{ogata1988} matched in
rates and total aftershock yield, an initial aftershock rate larger
by $S$ and, for Omori kernels, a late rate smaller by $1/S$ (Secs.~S5
and S7); the Omori tests above suggest that ETAS calibrations
inherit the same upward bias of the branching ratio. In neuronal
avalanches, branching parameters that count descendants per
ancestor \cite{beggs2003} return $q$ ($n$ from avalanche seeds),
whereas lagged-regression estimators \cite{wilting2018} read $r$
because $M^k=r^{k-1}M$ (Sec.~S8); their disagreement signals
sterile offspring. Where genealogies are recorded (contact
tracing, retweet cascades), the fraction of triggered events
without offspring plateaus at $\eta$ at large expected
productivity instead of decaying as $e^{-K}$ (Sec.~S5).

Effective sterility suffices for these phenomena. Giving terminal events a small mean productivity $\epsilon$ changes the spectral radius in Eq.~(\ref{matrix}) to $r+\eta\epsilon$ when both types share the same daughter-type probabilities. Thus a fixed margin below unity preserves the large-productivity regime (Supplemental Material, Sec.~S4). Comparable tests can separate reception from onward transmission in epidemic, biological and social cascades (Sec.~S7).


\section*{End Matter}
\textit{Cluster moments and spectrum.} Let $H(z)=\E[z^C]$ for the fertile immigrant cluster. Conditional Poisson thinning gives
\begin{equation}
H(z)=z\E\!\left[e^{nW[(1-\eta)(H(z)-1)+\eta(z-1)]}\right].
\label{pgf}
\end{equation}
For Eq.~(\ref{fano}), partition ordered pairs of distinct events into ancestral and collateral pairs. A fertile parent of productivity $K$ has $K/(1-r)$ mean descendants, giving twice this many ordered ancestral pairs. Each collateral pair has a unique most recent common ancestor. Its distinct direct daughters form $K^2$ ordered pairs on average, with independent branches of mean size $(1-\eta)\E[C]+\eta=1/(1-r)$. Summing over the mean $1/(1-r)$ fertile events with independent marks gives
\begin{equation}
\E[C(C-1)]=\frac{1}{1-r}\left[\frac{2n}{1-r}+\frac{n^2m_2}{(1-r)^2}\right].
\label{D}
\end{equation}
For a stationary Poisson cluster process, $\Var(N_T)/T\to\mu\E[C^2]$: integrate the overlap of the counting window translated by the two event delays and apply dominated convergence for finite $\E[C^2]$. Division by $\bar\lambda=\mu S/(1-r)$ gives Eq.~(\ref{fano}). The same window-overlap argument for $k$-tuples yields $\kappa_k(N_T)/T\to\mu\E[C^k]$ for a finite $k$th cluster moment, where $\kappa_k$ denotes the $k$th cumulant.

For a cluster, let $A_C(\omega)=\sum_{i\in C}e^{-i\omega t_i}$, with $t_i$ relative to its immigrant. Poisson splitting gives $U=\E[A_C]$ [Eq.~(\ref{U})], the transfer function for immigrant-rate modulation. Conditional on $K$, the mean is $1+Ka/(1-ra)$ and the complex variance $\E[|A_C-\E[A_C|K]|^2|K]$ equals $K[(1-\eta)Q+\eta]$, where $Q=\E[|A_C|^2]$. Averaging the conditional raw second moment and solving for $Q$ gives
\begin{equation}
(1-r)Q=S+2\operatorname{Re}(U-1)+m_2|U-1|^2.
\label{Q}
\end{equation}
Independence of immigrant clusters gives $S_N=\mu Q$, hence Eq.~(\ref{fr}). The linear response term counts ancestor--descendant correlations, and the squared term counts correlations between separate branches of a common ancestor.
For a single-type process in which every event, immigrant
included, has fertility $rW$, the same conditioning gives
$(1-r)Q=1+2\operatorname{Re}(U-1)+m_2|U-1|^2$ with
$U=1/(1-ra)$ and $\bar\lambda=\mu/(1-r)$, so that
$\mathcal P=(1-r)Q=|U|^2+(m_2-1)|U-1|^2$; at $\omega=0$ this is
Eq.~(\ref{ineq}), with equality only for deterministic fertility.

\textit{Maximum-likelihood tests.} For an intensity
$\mu+\alpha h(t)$ with free $\mu$ and $\alpha$,
$\mu\partial_\mu\ln\mathcal L+\alpha\partial_\alpha\ln\mathcal L=N_T-\Lambda(T)$,
with $\Lambda$ the compensator, so the MLE satisfies
$\hat\Lambda(T)=N_T$ and $1-\hat n\to\hat\mu/\bar\lambda$. Catalogues
with $W=1$, $r=0.5$, $\bar\lambda=2$ and
$n\in\{0.5,2,5,10,20,50,100\}$ (two seeds; $n=0.5$ is the ordinary
Hawkes control) hold about $4\times10^5$ events for exponential
delays ($\nu=1$) and $2\times10^5$ for Omori delays
$\theta c^\theta(t+c)^{-1-\theta}$ ($\theta=0.5$, $c=1$). Ordinary
Hawkes models of the same kernel family, all kernel parameters
free, were fitted by MLE (Sec.~S8). The controls return
$\hat n=0.496$ and $0.467$.

\clearpage
\onecolumngrid
\begin{center}
{\Large\bfseries Supplemental Material for ``Diverging Fluctuations without Critical Slowing Down in Self-Exciting Systems''\par}
\vspace{0.8em}
{\large D. Sornette\par}
\vspace{0.4em}
{\small Institute of Risk Analysis, Prediction and Management (Risks-X), Southern University of Science and Technology, Shenzhen, China\par}
\vspace{0.4em}
{\small (Dated: 21 December 2026)\par}
\end{center}
\vspace{0.8em}
\twocolumngrid

\setcounter{section}{0}
\setcounter{subsection}{0}
\setcounter{equation}{0}
\setcounter{figure}{0}
\setcounter{table}{0}
\renewcommand{\theHsection}{supp.\arabic{section}}
\renewcommand{\theHsubsection}{\theHsection.\arabic{subsection}}
\renewcommand{\theHequation}{supp.\arabic{equation}}
\renewcommand{\theHfigure}{supp.\arabic{figure}}
\renewcommand{\theHtable}{supp.\arabic{table}}

\setcounter{secnumdepth}{1}
\renewcommand{\thesection}{S\arabic{section}}
\renewcommand{\theequation}{S\arabic{equation}}
\renewcommand{\thefigure}{S\arabic{figure}}
\renewcommand{\thetable}{S\arabic{table}}

\section{Model, notation, and exact cluster law}
This supplement extends the general sterile-offspring Hawkes (SO-Hawkes) model developed in the Letter. Let $n$ denote the average direct productivity of a fertile event, $W>0$ an independent dimensionless mark with $\E W=1$, $K=nW$ the conditional mean number of direct daughters, $\eta$ the sterile fraction of daughters, $r=(1-\eta)n$ the fertile reproduction ratio, $s=\eta n$ the mean number of sterile daughters per fertile parent, $S=1+s$, with $r<1$. All events are observed. A common normalized waiting-time density $g$ gives causal triggering. Fertile immigrants form a Poisson process with rate $\mu$. Ordinary random-fertility and multitype Hawkes processes provide the mathematical foundation \cite{SM:hawkes,SM:oakes,SM:bremaud}. We study the independent limit $n\to\infty$ at fixed $r$.

\subsection{Existence and stationarity}
Under the model assumptions, with $0<\mu<\infty$ and finite $n$,
a stationary SO-Hawkes process on the real line with finite mean
intensity exists if and only if $\rho(M)=r=(1-\eta)n<1$.
\textit{Proof.} Independent Poisson thinning with probability
$1-\eta$ selects fertile daughters, yielding a reproductive
backbone with mean offspring number $r$. Starting from a fertile
immigrant, the expected numbers of fertile and observable
descendants in generation $j\geq1$ are respectively $r^j$ and
$nr^{j-1}$. For $r<1$, summation over all generations, including
the immigrant, gives the mean cluster size $\E[C]=S/(1-r)$ and, by
stationary Poisson immigration, the mean intensity
$\bar\lambda=\mu S/(1-r)$. The superposition of independent
immigrant clusters constructs a stationary process with finite
expected count $\bar\lambda T$ in any interval of length $T$,
ensuring local finiteness. Conversely, stationarity with finite
fertile intensity $\bar\lambda_F$ requires the balance
$\bar\lambda_F=\mu+r\bar\lambda_F$ between immigration and fertile
reproduction, which admits a finite positive solution precisely
when $r<1$. $\square$

\subsection{Exact cluster law}
For the number $B$ of fertile and the number $J$ of sterile events in one immigrant cluster, including the immigrant in $B$, the joint generating function satisfies
\begin{equation}
\mathcal H(u,v)=u\E\exp\{W[r(\mathcal H(u,v)-1)+s(v-1)]\}.
\end{equation}
The total cluster count is $C=B+J$, with generating function $H(z)=\mathcal H(z,z)$. The singleton probability is $H'(0)=\E e^{-nW}$, independent of $\eta$. At constant $W=1$, the fertile size follows the Borel distribution \cite{SM:dwass}, and independent Poisson splitting gives the exact observed-size law
\begin{equation}
\begin{split}
\Pp(C=k)&=\sum_{b=1}^k\frac{e^{-rb}(rb)^{b-1}}{b!}\\
&\quad\times\frac{e^{-sb}(sb)^{k-b}}{(k-b)!}.
\end{split}
\end{equation}
The conditional terminal count $J|B=b$ has distribution Poisson$(sb)$. This formula provides an efficient exact numerical benchmark. For general $W$, write $X=\sum_{i\in\mathcal T_F}W_i$ over the fertile tree. Conditional on that tree, $C_n=B+\operatorname{Poisson}[(n-r)X]$. The two-scale limit follows from
\begin{equation}
\begin{split}
\E[C_n/n\mid\mathcal T_F]&=X+(B-rX)/n,\\
\Var(C_n/n\mid\mathcal T_F)&=(n-r)X/n^2.
\end{split}
\end{equation}
It remains valid for integrable $W$, including infinite variance. With $m_2=\E W^2<\infty$, the recursion $X=W+\sum_{j=1}^{N_F}X_j$, where $N_F|W\sim\operatorname{Poisson}(rW)$, yields
\begin{equation}
\E X=(1-r)^{-1},\qquad \E X^2=m_2(1-r)^{-3}.
\end{equation}
It follows that the limiting squared coefficient of variation is $m_2/(1-r)-1$. For $W=1$, the exact mean-square rescaling error is $(n-r+1)/(n^2(1-r))$; the first term comes from terminal Poisson fluctuations, and the second from the finite fertile count. The size distribution is thus a pure dilation: $C_n/n$ converges to $X$, whose law does not depend on $n$.

\subsection{Sterile immigrants and the fertility asymmetry}
Let sterile immigrants arrive independently at rate $\mu_S$. The
total rate is $\mu\mathcal A+\mu_S$, with $\mathcal A=S/(1-r)$, and
the exogenous rate is $\mu+\mu_S$, so that the observable
endogenous fraction is
$q_{\rm obs}=1-(\mu+\mu_S)/(\mu\mathcal A+\mu_S)$. If exogenous
events were fertile with the same probability $1-\eta$ as
offspring, then $\mu_S/\mu=\eta/(1-\eta)$ and, using
$(1-\eta)S=1-\eta+\eta r$,
\begin{equation}
1-q_{\rm obs}=\frac{1}{(1-\eta)\mathcal A+\eta}
=\frac{1-r}{1-\eta+\eta r+\eta(1-r)}=1-r,
\end{equation}
so $q_{\rm obs}=r$ exactly. More generally, an exogenous event that
is fertile with probability $p_0$ generates on average
$1+p_0n/(1-r)$ observable events. The high-productivity regime
therefore requires $p_0n\gg1-r$, i.e., exogenous events far more
often fertile than offspring ($p_0\gg r/n$). With $p_0=1-\eta$,
SO-Hawkes is a single-type random-fertility Hawkes process with a
zero-inflated fertility law and obeys $F_\infty\geq\mathcal A^2$
(Sec.~S5): the violation of this bound measures the asymmetry.

\subsection{Neyman--Scott limit} At $r=0$ ($\eta=1$), each
immigrant has $\operatorname{Poisson}(nW)$ sterile daughters and
SO-Hawkes reduces to a Neyman--Scott cluster process
\cite{SM:neymanscott}. All formulas of the Letter hold with $X=W$; the
fertile genealogy, and with it the dependence on $1-r$, disappears.
For $0<r<1$ the fertile backbone is a full Hawkes cascade, and $n$
and $1-r$ are independent controls up to the critical limit
$r\to1$.

\subsection{Non-normality} The mean offspring matrix
$M=\begin{pmatrix}r&s\\0&0\end{pmatrix}$ has eigenvalues $r$ and $0$
and Frobenius norm $\|M\|_F^2=r^2+s^2$, so Henrici's departure from
normality \cite{SM:henrici} is
$\dep(M)=(\|M\|_F^2-\sum_i|\lambda_i|^2)^{1/2}=s$. The resolvent
$(I-M)^{-1}=\begin{pmatrix}(1-r)^{-1}&s(1-r)^{-1}\\0&1\end{pmatrix}$
gives the mean composition of a fertile-rooted cluster, $1/(1-r)$
fertile and $s/(1-r)$ sterile events, with total $\mathcal A$. The
spectral estimate is $1/(1-\rho(M))$, so that
$\mathcal A[1-\rho(M)]=S=1+\dep(M)$. The departure from normality
is not invariant under rescaling of the type coordinates; the
event-counting basis is the natural one because every observable
in the Letter counts events with unit weight.

\section{Heavy-tailed fertility and two-parameter crossover}
Suppose $\Pp(W>w)\sim a_0 w^{-\gamma}$, $1<\gamma<2$. Its Laplace transform has expansion $\phi(v)=1-v+A_\gamma v^\gamma+o(v^\gamma)$, where $A_\gamma=-a_0\Gamma(1-\gamma)>0$. With $h=1-L(u)$, where $L$ is the Laplace transform of $X$, the fixed-point equation yields
\begin{equation}
(1-r) h=u-A_\gamma(u+rh)^\gamma+o((u+rh)^\gamma).
\end{equation}
At fixed $r<1$ and $u\downarrow0$, $u+rh\sim u/(1-r)$, and thus
\begin{equation}
L(u)=1-u/(1-r)+A_\gamma u^\gamma/(1-r)^{\gamma+1}+o(u^\gamma).
\end{equation}
A Tauberian argument gives $\Pp(X>x)\sim a_0(1-r)^{-(\gamma+1)}x^{-\gamma}$. At $r=1$, the critical fertile tree becomes extinct almost surely for the nondegenerate mixed-Poisson law; its weighted size is finite almost surely with infinite mean. The dominant balance is $u\sim A_\gamma h^\gamma$, and therefore
\begin{equation}
\Pp(X>x)\sim\frac{A_\gamma^{-1/\gamma}}{\Gamma(1-1/\gamma)}x^{-1/\gamma}.
\end{equation}
For $(1-r)\ll1$, the crossover follows by balancing $(1-r) h$ and $A_\gamma h^\gamma$, giving $h_\times\asymp((1-r)/A_\gamma)^{1/(\gamma-1)}$ and $u_\times\asymp(1-r)^{\gamma/(\gamma-1)}A_\gamma^{-1/(\gamma-1)}$. In the large-productivity limit the crossover in total observable size is thus
\begin{equation}
C_\times\asymp n A_\gamma^{1/(\gamma-1)}(1-r)^{-\gamma/(\gamma-1)}.
\end{equation}
This is a crossover scale, with a heavy subcritical tail. Under regular local-tail assumptions the corresponding probability mass exponents are $1+1/\gamma$ in the near-critical range and $1+\gamma$ in the ultimate subcritical tail. These genealogical exponents are established in ETAS branching theory \cite{SM:saichev}; the extra factor $n$ is due to proliferation of terminals. Scale-free ranges wider than the $W=1$ window $n\ll C\ll C_*$ of Eq.~(\ref{envelope}), of relative extent $C_*/n=1/(r-1-\ln r)$ (Sec.~S3), therefore require either this heavy-tailed productivity or a separate critical limit $r\to1$. With finite $m_2$, the quadratic term replaces the fractional term and the characteristic crossover of $X$ is proportional to $m_2(1-r)^{-2}$; a genuine exponential cutoff requires additional light-tail assumptions. In particular, a finite second moment alone permits power-law ultimate tails. With a Gutenberg--Richter magnitude distribution $\Pp(M-m_0>x)=e^{-\beta x}$ and productivity proportional to $e^{\alpha(M-m_0)}$, $\gamma=\beta/\alpha$; a finite upper magnitude imposes a crossover to finite moments.

\section{Macroscopic avalanches: limits and numerical validation}
\subsection{Cluster decomposition and size limit} The diverging fluctuations of Eq.~(7) of the Letter are
carried by rare clusters of size of order $n$. Poisson splitting
separates each cluster into its fertile tree $\mathcal T_F$, formed
by the immigrant and its fertile descendants, and its sterile
events. $\mathcal T_F$ is a Galton--Watson tree in which an event of
mark $W$ has $\operatorname{Poisson}(rW)$ fertile daughters; at
fixed $r$, its size $B$ and its total normalized productivity
$X=\sum_{i\in\mathcal T_F}W_i$ do not depend on $n$, and given
$\mathcal T_F$ the number of sterile events is
$\operatorname{Poisson}[(n-r)X]$. Hence
\begin{equation}
C_n=B+\Pi_n,\ \ \Pi_n|\mathcal T_F\sim\operatorname{Poisson}[(n-r)X],\ \ C_n/n\xrightarrow{\Pp}X
\label{sizeS}
\end{equation}
along the high-productivity limit [Eq.~(5) of the Letter], for the
same random variable $X$: given the tree, $C_n/n$ has conditional
mean $X+(B-rX)/n$ and conditional variance $(n-r)X/n^2\to0$, and
Chebyshev's inequality with $B,X<\infty$ almost surely gives the
limit in probability. Decomposing $\mathcal T_F$ at its root,
$X=W+\sum_{j=1}^{N}X_j$, with $N|W\sim\operatorname{Poisson}(rW)$ and
$X_j$ independent copies of $X$, so that the law of $X$ has the
Laplace transform
\begin{equation}
L(u)=\E[e^{-uX}]=\E\!\left[e^{-W[u+r(1-L(u))]}\right].
\label{lapS}
\end{equation}
Taking expectations in the root decomposition gives
$\E[X]=1+r\E[X]$ and $\E[X^2]=r\E[X^2]+m_2(1+r\E[X])^2$, hence
$\E[X]=(1-r)^{-1}$ and $\E[X^2]=m_2/(1-r)^3$; mixed-Poisson moments
ensure convergence for finite corresponding mark moments (Sec.~S1).
For $W=1$, $X=B$ follows the Borel law \cite{SM:dwass}; the resulting
size distribution and its cutoff are derived below.

\subsection{Compound-Poisson limit} At fixed
mean activity $\bar\lambda$, $\mu_n=\bar\lambda/\mathcal A$ decreases
as $1/n$, so a time window of order $n$ contains a finite number of
immigrant clusters. On this macroscopic clock,
\begin{equation}
\frac{N_n((0,nt])}{n}\xrightarrow{\rm f.d.d.}\sum_{j=1}^{P(t)}X_j,
\label{cpS}
\end{equation}
where $P(t)$ is a Poisson process of rate $\bar\lambda(1-r)$, the
$X_j$ are independent copies of $X$, and f.d.d.\ denotes convergence
of finite-dimensional distributions. This holds for any fixed
normalized delay density, including infinite mean delays. To prove
it, collapse each cluster to mass $C_n/n$ at its rescaled immigrant
time. The resulting Poisson process has rate
$n\mu_n\to\bar\lambda(1-r)$ and jump law converging to $X$. On a
bounded macroscopic interval $I$, an event delayed by $v$ changes
its membership relative to its immigrant on a set of immigrant times
of measure at most $2\min(v/n,|I|)$. The expected mass error is
bounded by
\begin{equation}
2n\mu_n\E\left[\frac1n\sum_{i\in C_n}\min(v_i/n,|I|)\right].
\end{equation}
The fertile contribution is bounded by $|I|\E[B/n]$. Given the tree,
the terminal contribution in the expectation is
\begin{equation}
\frac{n-r}{n}\sum_{i\in\mathcal T_F} W_i
\int_0^\infty g(u)\min((t_i+u)/n,|I|)\,\dd u.
\end{equation}
Dominated convergence with integrable bound $|I|X$ makes the error
vanish for any finite collection of intervals, including immigration
from the infinite past. Rare macroscopic bursts thus replace the
diffusive dynamics of nearly unstable Hawkes processes.

\subsection{Fixed immigration rate and fixed windows}
\begin{figure}[t]
\includegraphics[width=\columnwidth]{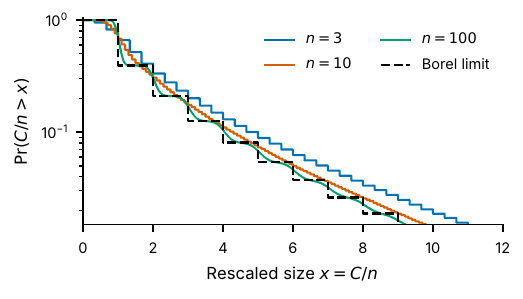}
\caption{Convergence of the rescaled total avalanche size at fixed reproductive ratio $r=0.5$ and constant fertile productivity $n$, with $\eta=1-r/n$. Colored curves show empirical survival probabilities of $C_n/n$ for $n=3,10,100$, estimated using 300,000 simulated fertile trees with independently sampled terminal populations. The dashed curve is the Borel survival function for $B$, the total number of fertile events, including the immigrant. Here $C_n$ counts all events in an immigrant cluster.}
\label{fig:size}
\end{figure}

At fixed $\mu$, the sterile component conditional on the stationary fertile backbone is a Poisson process with intensity $(n-r)\sum_i W_i g(t-t_i)$, where $g(u)=0$ for $u\le0$. For any bounded interval $I$, the count divided by $n$ converges in probability, under the common-backbone coupling, to
\begin{equation}
\int_I\sum_{i\in\mathcal T_F^{\rm stat}}W_i g(t-t_i)\,\dd t.
\end{equation}
Here $\mathcal T_F^{\rm stat}$ denotes all fertile events of the stationary process. The conditional law of large numbers follows from its finite conditional mean on bounded intervals. Figure~\ref{fig:size} illustrates the separate size limit $C_n/n\to X$ from Sec.~S1, using the same fixed reproductive ratio for every productivity. At fixed mean total activity $\bar\lambda$, $\mu_n=\bar\lambda(1-r)/(1+n-r)$ tends to zero and the macroscopic clock $t\mapsto nt$ gives the compound-Poisson limit (\ref{cpS}), in the sense of finite-dimensional distributions: the joint law of the rescaled counts at any finite collection of observation times converges to that of the compound-Poisson process. More generally, long-window cumulants of order $k\geq2$, per unit time at fixed $\bar\lambda$, grow as $\bar\lambda(1-r)n^{k-1}\E[X^k]$ for finite moments. For any fixed physical window, the chance of a nonempty window tends to zero: split all descendants into delays from their immigrant at most $R$ and delays greater than $R$. The first group intersects the window only if an immigrant occurs in an interval enlarged by $R$, a probability $O(\mu_n)$. The expected count of the second group is bounded by its stationary rate times window length, which tends uniformly to zero as $R\to\infty$ using the finite expected fertile tree mass and the common normalized delay density. This illustrates the difference between fixed-window intermittency and a fixed expected event rate.

\subsection{Numerical validation}
Let $Y(t)$ be the compound-Poisson limit with rate $\bar\lambda(1-r)$ and jump sizes $X$. Its Laplace transform is
\begin{equation}
\E e^{-uY(t)}=\exp\{-\bar\lambda(1-r) t[1-L(u)]\}.
\end{equation}
For $W=1$ and $r=0.5$, $\bar\lambda=2$, $t=2$, its mean and variance are 4 and 16, and its atom at zero is $e^{-2}=0.135335\ldots$. Figure~\ref{fig:avalanche}(a) and Table~\ref{tab:cp} verify the convergence for exponential delays. In the finite-$n$ simulations, counts are sampled exactly conditional on the fertile trees for a finite prehistory of 45 mean-delay units. The omitted contribution is exponentially small on the mean-response scale $1/(1-r)=2$.
For the constant-mark size simulations, the estimated long-window Fano factors from 300,000 trees at $r=0.5$ are 14.726, 42.912, 402.983, and 4003.228 for $n=3,10,100,1000$, compared with exact 14.714, 42.905, 402.990, and 4002.999. The exact mean-square rescaling error given in Sec.~S1 is also verified numerically.

\subsection{Cluster-size distribution and cutoff} For $W=1$ and
large $b$, Stirling's formula $b!\simeq\sqrt{2\pi b}\,b^be^{-b}$
turns the Borel law into
\begin{equation}
\Pp(B=b)\simeq\frac{b^{-3/2}e^{-b(r-1-\ln r)}}{r\sqrt{2\pi}},
\label{stirling}
\end{equation}
where $r-1-\ln r>0$ for $r\neq1$ and $r-1-\ln r\simeq(1-r)^2/2$ as
$r\to1$. The exponent $3/2$ is that of the total progeny of a
critical Galton--Watson tree; subcriticality adds the exponential
factor. Given $B=b$, the cluster size is $b$ plus a
$\operatorname{Poisson}(sb)$ variable, of mean $Sb$ and standard
deviation $\sqrt{sb}$. The conditional laws of successive $b$ are
centred a distance $S$ apart and overlap only for $b\gtrsim S$, i.e.,
$C\gtrsim S^2$; below, the exact law (S2) shows separate peaks at
$C\simeq Sb$, the Borel masses resolved by the limit $C_n/n\to X$.
Averaging over windows of width $S$ removes this lattice structure
and gives $\Pp(C=k)\simeq S^{-1}\Pp(B=k/S)$, hence
\begin{equation}
\Pp(C=k)\simeq\frac{\sqrt S\,k^{-3/2}e^{-k/C_*}}{r\sqrt{2\pi}},\qquad
C_*=\frac{S}{r-1-\ln r},
\label{envelope}
\end{equation}
which, with $S\simeq n$, is the envelope quoted in the Letter. The $k^{-3/2}$
range, from $k\simeq S$ to $C_*$, thus has relative extent
$1/(r-1-\ln r)$, independent of $n$: $5.2$ at $r=0.5$, $187$ at
$r=0.9$, and $\simeq2/(1-r)^2$ as $r\to1$.

\subsection{Singularity analysis} For $W=1$, Eq.~(14) of the Letter becomes
$H=z\exp[r(H-1)+s(z-1)]$. The positive branch point satisfies
$H_*=1/r$ and $\ln z_*+s(z_*-1)=r-1-\ln r$. Expanding about
$(z_*,H_*)$ gives
\begin{equation}
H(z)=\frac1r-\frac{\sqrt{2(1+sz_*)}}r
\sqrt{1-z/z_*}+O(1-z/z_*).
\end{equation}
The aperiodic cluster law has the corresponding coefficient
asymptotic
$\Pp(C=k)\sim\sqrt{(1+sz_*)/(2\pi r^2)}\,k^{-3/2}z_*^{-k}$ as
$k\to\infty$ at fixed $n$ and $0<r<1$. For large $n$, $z_*\to1$ with
$\ln z_*\simeq(r-1-\ln r)/S$, so that $1+sz_*\simeq S$ and
$z_*^{-k}\simeq e^{-k/C_*}$: the singularity analysis, exact as
$k\to\infty$, and the Stirling route, which extends the envelope
down to $k\gg n$, agree.

\subsection{Numerical check of the cutoff} For $(r,n)=(0.5,100)$, $(0.9,100)$ and
$(0.9,1000)$, the exact cutoffs $1/\ln z_*$ are $520.8$, $18{,}674$
and $186{,}568$, against $S/(r-1-\ln r)=520.3$, $18{,}674$ and
$186{,}568$; the $r\to1$ form $2n/(1-r)^2$ gives $800$, $20{,}000$
and $200{,}000$, so that it overestimates $C_*$ by 54\% at $r=0.5$.
Averaged over windows of width $S$, the exact law (S2) agrees with
Eq.~(\ref{envelope}), evaluated with $C_*=n/(r-1-\ln r)$ and prefactor
$\sqrt n$ as in the Letter, to within 6.5\% for $k\geq7n$ in all
three cases, with a residual lattice modulation of up to 25\% at
$2n\leq k<7n$. For $W=1$ the squared
coefficient of variation of $C_n$ tends to $r/(1-r)$ (Sec.~S1),
whereas ordinary Hawkes with the same gain, whose cluster law is
Borel with parameter $q$, has $q/(1-q)=n/(1-r)$ and cutoff
$1/(q-1-\ln q)\simeq2S^2/(1-r)^2$.
\begin{figure}[t]
\includegraphics[width=\columnwidth]{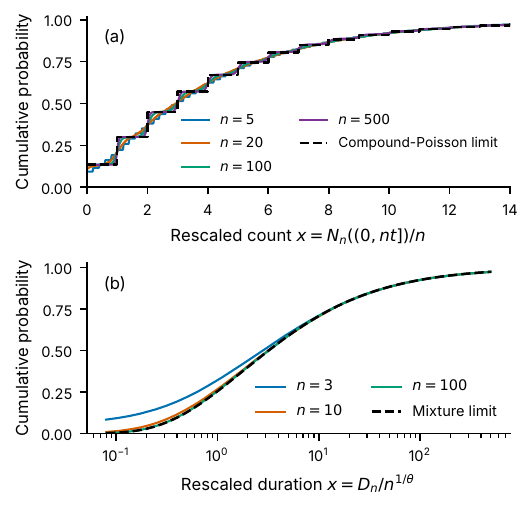}
\caption{Macroscopic intermittency and extreme durations at fixed $r=0.5$ and $W=1$. (a) Empirical cumulative distribution of $N_n((0,nt])/n$ for $t=2$, $n=5,20,100,500$, each estimated from 50,000 independent catalogues with $\bar\lambda=2$ events per mean direct delay and immigrant rate $\mu_n=\bar\lambda(1-r)/(1+n-r)$. Direct delays are exponential with unit mean, with 45 mean-delay units of prehistory. Dashed: exact compound-Poisson limit [Eq.~(\ref{cpS})], with Poisson mean 2 and Borel jump law of parameter $r$. (b) Cumulative distribution of the rescaled last-event duration $D_n/n^{1/\theta}$ for $n=3,10,100$, using 300,000 simulated fertile trees with direct-delay survival $(1+t)^{-\theta}$, $\theta=0.7$, and time in microscopic offset units. Dashed: limiting mixture $\E[\exp(-Bx^{-\theta})]$ [Eq.~(\ref{duration})], where $x=D_n/n^{1/\theta}$ and $B$ is the fertile-tree size. Terminal maxima are sampled from their exact conditional Poisson distribution. In both panels $\eta=1-r/n$.}
\label{fig:avalanche}
\end{figure}
\begin{table}[t]
\caption{Macroscopic count validation for the configurations of Fig.~\ref{fig:avalanche}(a). $Y_n=N_n((0,2n])/n$; $p_0^{\rm win}$ is the probability of an empty observed window. The limit is exact; other entries are Monte Carlo estimates from 50,000 catalogues per row.}
\label{tab:cp}
\begin{ruledtabular}
\begin{tabular}{rrrr}
$n$&$\E Y_n$&$p_0^{\rm win}$&$\Var Y_n$\\
5&4.0322&0.09314&15.3654\\
20&4.0112&0.11280&15.8799\\
100&4.0006&0.12892&15.8387\\
500&3.9899&0.13270&16.0652\\
Limit&4&0.13534&16\\
\end{tabular}
\end{ruledtabular}
\end{table}
\begin{table}[t]
\caption{Validation of heterogeneous productivity at $r=0.5$, with $W\sim\mathrm{Gamma}(2,1/2)$ (shape 2, scale $1/2$), so $m_2=1.5$. For 200,000 fertile trees, $\E X$ is estimated as 2.00593 and $\E X^2$ as 12.13489, versus exact 2 and 12. $C_n$ includes both event types and the root. $F_\infty$ is the long-window Fano factor; ``MC'' denotes the ratio of empirical second to first cluster moments.}
\begin{ruledtabular}
\begin{tabular}{rrrr}
$n$&$\E(C_n/n)$, MC&$F_\infty$, MC&$F_\infty$, exact\\
10&2.10591&62.392&61.952\\
100&2.01622&607.079&601.995\\
1000&2.00675&6050.533&6002.000\\
\end{tabular}
\end{ruledtabular}
\end{table}

\section{Weakly fertile offspring and coarse graining}
Effective terminal populations can have weak but positive productivity $\epsilon$. For both types with common daughter fertility probability $p=r/n$, the mean matrix is
\begin{equation}
M_\epsilon=\begin{pmatrix}np&n(1-p)\\\epsilon p&\epsilon(1-p)\end{pmatrix},\quad
\rho(M_\epsilon)=r+\eta\epsilon.
\end{equation}
The rank-one structure gives a mean fertile-root descendant count $n/(1-r-\eta\epsilon)$. Thus a uniform bound $\epsilon<1-r$ preserves the high-gain, stable regime, with finite distance from the shifted critical point. The exact zero-state model is the simplest limit. In a physical setting, weak productivity can arise from dissipation of energy or information, scarce receptive targets, limited contacts, resource exhaustion, or terminal differentiation. The distinction concerns propagation over a specified scale; a single event can be terminal in one channel and fertile in another. The extension to multiple channels involves a next-generation operator and a spectral stability condition. A high-productivity regime then requires a large coupling to weakly returning channels. These are testable modeling hypotheses, distinct from a universal claim that all systems share a fixed sterile fraction.

\section{Response, spectra, and identifiability}
\subsection{Mean response of fertile roots}
The normalized delay distribution of a descendant of a known fertile immigrant is a sum of iid delays with geometrically distributed generation index. The Laplace transform is $(1-r)\tilde g/(1-r\tilde g)$, where $\tilde g(z)=\int_0^\infty e^{-zt}g(t)\,\dd t$. For a fertile root of productivity $K$, the unnormalized descendant rate $R_K(t)=K\sum_{j\ge1}r^{j-1}g^{*j}(t)$ has Laplace transform
\begin{equation}
\widetilde R_K(z)=\frac{K\tilde g(z)}{1-r\tilde g(z)}.
\end{equation}
The total expected descendants equal $K/(1-r)$. For exponential delays with rate $\nu$, the rate is $K\nu e^{-\nu(1-r)t}$. For the Omori density $g(t)=\theta c^\theta/(t+c)^{1+\theta}$, $0<\theta<1$, one has $\tilde g(z)=1-A_\theta z^\theta+o(z^\theta)$, $A_\theta=\Gamma(1-\theta)c^\theta$. Near reproductive criticality the denominator is $(1-r)+rA_\theta z^\theta$, giving the crossover time $t^*=[rA_\theta/(1-r)]^{1/\theta}$. For $c\ll t\ll t^*$ the rate scales as $K t^{-(1-\theta)}/[rA_\theta\Gamma(\theta)]$, while for $t\gg t^*$ the rate approaches $K g(t)/(1-r)^2$ by the subexponential convolution property \cite{SM:helm}. The former range requires $t^*\gg c$. The characteristic crossover or relaxation scale and the normalized descendant distribution are independent of $n$ at fixed $r$. Matching the immigration rate and total activity to ordinary Hawkes requires its branching ratio $q=n/S$, and matching a known fertile-root productivity $K$ requires its direct productivity $K/S$. For the cumulative response to time $T$, write
\begin{equation}
A_a(T)=\sum_{j\ge1}a^{j-1}\int_0^Tg^{*j}(v)\,\dd v.
\end{equation}
The ratio of mean counts of descendants of known fertile roots is $S A_r(T)/A_q(T)$. Since $q\ge r$, the geometric generation index is stochastically larger in the matched ordinary Hawkes model. Since the delays are positive, the normalized cumulative descendant count is larger in SO-Hawkes, yielding
\begin{equation}
1\le\frac{S A_r(T)}{A_q(T)}\le S.
\end{equation}
For a continuous density with $0<g(0^+)<\infty$, the short-window ratio tends to $S$; for subexponential $g(t)\sim c_0t^{-1-\theta}$ with $\theta>0$ and the standard renewal-tail regularity, the late-time rate ratio tends to $1/S$. At finite $T$, a typical event of the stationary baseline model is fertile with probability $1/S$, which gives a cumulative mean descendant-count ratio $A_r(T)/A_q(T)\le1$. In a triggered-only sample the fertility probability is $1-\eta$. Hence causal-root classification is essential. A typical-event conditional rate additionally includes its ancestors and collateral relatives and differs from its own causal descendants.

\subsection{Spectral identifiability}
For an ordinary unmarked Hawkes process with exponential delay density $\nu e^{-\nu t}$, the normalized spectrum is a Lorentzian plus its shot-noise baseline. The SO-Hawkes fluctuation--response relation gives the same functional form for any $m_2=\E[W^2]<\infty$:
\begin{equation}
\mathcal P(\omega)=1+\frac{\nu^2[2n(1-r)+n^2m_2]}{S[(\nu(1-r))^2+\omega^2]}.
\label{lorentz}
\end{equation}
Consequently, the spectrum alone is exactly reproduced by an ordinary Hawkes model with a different kernel rate $\nu_{\rm eff}$ and branching ratio $q_{\rm spec}$:
\begin{equation}
q_{\rm spec}=1-F_\infty^{-1/2},\qquad
\nu_{\rm eff}=\nu(1-r)/(1-q_{\rm spec}).
\end{equation}
Its baseline immigration rate can be chosen to match $\bar\lambda$. This is a concrete second-order identifiability limitation. At fixed $r$ and large $n$, $1-q_{\rm spec}\propto n^{-1/2}$, whereas the mean-matched $1-q\propto n^{-1}$. Both apparent ratios approach one through different scalings, while the actual reproductive distance $1-r$ remains fixed. For $W=1$, the ordinary Hawkes response gain inferred from matching the spectrum alone is $\sqrt{F_\infty}$, as opposed to the SO-Hawkes gain $\mathcal A$; their ratio decreases as $n^{-1/2}$. The distinct responses of these spectrally identical models are illustrated in Fig. 2 of the Letter. The ordinary fit can preserve the observed relaxation scale by changing its direct memory rate. This explains why response calibration, independently observed exogenous impulses, or genealogical information matter. Even frequency-resolved measurements of $U$ and $\mathcal P$ can have rank-deficient predictors when $g$ is exponential: $\operatorname{Re}(U-1)$ and $|U-1|^2$ are proportional. Multiple memory scales or independently measured fertility dispersion help identify $S$ and $m_2$ separately.

\subsection{Spontaneous correlation time} By Eq.~(\ref{lorentz}),
the covariance density of spontaneous counts decays as
$e^{-|t|/\tau_c}$ with $\tau_c=1/[\nu(1-r)]$ for every $n$ and
$m_2$. For a general kernel, Eq.~(11) of the Letter with
$U-1=na/(1-ra)$ gives
$\mathcal P-1=[2n\operatorname{Re}(a/(1-ra))+m_2n^2|a/(1-ra)|^2]/S$,
whose normalized shape $(\mathcal P(\omega)-1)/(\mathcal P(0)-1)$
converges as $n\to\infty$ to $(1-r)^2|a|^2/|1-ra|^2$, independent
of $n$; for Omori kernels the corresponding scale is the crossover
time $t^*$ above. Multiplying Eq.~(7) of the Letter by
$(1-r)^2=(\nu\tau_c)^{-2}$ gives the exact relation
$F_\infty=(\nu\tau_c)^2[(1-r)^2+2q(1-r)+qnm_2]$, which reduces to
$F_\infty=(\nu\tau_c)^2$ for ordinary unmarked Hawkes ($s=0$, $W=1$).
The bracket, of order $nm_2$, measures the vertical displacement in
the $(\tau_c,F_\infty)$ plane of Fig.~1 of the Letter.

\subsection{Fluctuation--response inequality} Consider any
univariate Hawkes process in which every event, immigrant
included, has fertility $rW$ with i.i.d.\ $W$, $\E W=1$,
$m_2=\E W^2$. Conditioning on the root mark as in the End Matter
of the Letter gives $U=1/(1-ra)$ and
$(1-r)Q=1+2\operatorname{Re}(U-1)+m_2|U-1|^2$. With
$\bar\lambda=\mu/(1-r)$ and $|U|^2=1+2\operatorname{Re}(U-1)+|U-1|^2$,
\begin{equation}
\mathcal P(\omega)=|U(\omega)|^2+(m_2-1)|U(\omega)-1|^2\geq|U(\omega)|^2,
\end{equation}
and at $\omega=0$, $F_\infty-\mathcal A^2=(m_2-1)(\mathcal A-1)^2\geq0$.
For SO-Hawkes, Eq.~(11) of the Letter at $\omega=0$ gives
$F_\infty-1=[2(\mathcal A-1)+m_2(\mathcal A-1)^2]/S$, so that
$F_\infty<\mathcal A^2$ if and only if
$S(\mathcal A+1)>2+m_2(\mathcal A-1)$. We checked this equivalence on
a grid of $(n,r,m_2)$ and the single-type identity by Monte Carlo
with Gamma marks ($r=0.6$, $m_2=3$, $\omega=0.3$, 60,000 clusters:
$\mathcal P=7.29$ against the predicted 7.24 and $|U|^2=4.36$).

\subsection{Zero inflation of offspring counts}
At a fixed $K$, a triggered event produces zero realized direct daughters with probability $\eta+(1-\eta)e^{-K}$. Under independent detection with exposure $e_i\in[0,1]$, replace $K$ by $e_iK$. Thus
\begin{equation}
\Pp(N_i^{\rm det}=0\mid K,\text{ triggered})=
\eta+(1-\eta)e^{-e_iK}.
\end{equation}
A plateau at large $e_iK$ identifies an atom at zero under idealized detection and known parentage. Continuous small fertilities, missed events, finite exposure, correlated environments, and uncertainty in parentage motivate alternative models and predictive tests.

\section{Likelihood and estimation with latent fertility}
\subsection{Exact likelihood}
For a catalogue $0<t_1<\cdots<t_N<T$ with observed candidate fertility marks $W_i$, let $Z_i=1$ indicate a fertile event and $Z_i=0$ a sterile event. Given the latent history and empty prehistory, define $J(t)=\sum_{t_i<t} Z_i nW_i g(t-t_i)$, $p=1-\eta$, and the two intensities
\begin{equation}
\lambda_F(t)=\mu+pJ(t),\quad
\lambda_S(t)=\eta J(t).
\end{equation}
With $G(t)=\int_0^tg(v)\,\dd v$, the exact time likelihood marginalized over fertility states is
\begin{equation}
\begin{split}
\mathcal L&=\sum_{Z\in\{0,1\}^N}\exp\left[-\mu T-\sum_i Z_i nW_iG(T-t_i)\right]\\
&\quad\times\prod_i[\mu+pJ(t_i)]^{Z_i}[\eta J(t_i)]^{1-Z_i}.
\end{split}
\end{equation}
Include the independent mark-density likelihood if the marks are observed and its parameters are fitted. If the marks are latent, integrate over their joint prior as well. In forecasting, the intensity is the filtered conditional expectation of $\mu+J(t)$ given the observed history. The full-catalogue posterior instead conditions on future observations inside the estimation window. A stationary likelihood incorporates prehistory or integrates over its posterior.

\subsection{Expectation--maximization}
A complete-data expectation--maximization formulation introduces parent indicators $b_i\in\{0,1,\ldots,i-1\}$, with zero denoting immigration. Given $Z$, the parent weights for a fertile daughter are proportional to $\mu$ for immigration and $pZ_j nW_jg(t_i-t_j)$ for parent $j$; for a sterile daughter they are proportional to $\eta Z_j nW_jg(t_i-t_j)$ for parent $j$. With the posterior expected immigrant, triggered, and sterile-triggered counts $\widehat I,\widehat D,\widehat J$, and posterior fertile probabilities $\widehat Z_i$, unconstrained M-step updates for fixed $W,g$ are
\begin{equation}
\begin{split}
\mu^{\rm new}&=\widehat I/T,\\
n^{\rm new}&=\widehat D/\sum_i\widehat Z_iW_iG(T-t_i),\\
\eta^{\rm new}&=\widehat J/\widehat D.
\end{split}
\end{equation}
For finite-mean stationary fitting, maximize the same expected complete log likelihood subject to $(1-\eta)n<1$; constrained updates replace the simple unconstrained expressions when necessary. The E-step can use collapsed Gibbs updates for $Z$ and conditional parent weights. Each update compares the complete time likelihood for $Z_i=1$ and $Z_i=0$ with other states fixed; the posterior odds incorporate all later event factors and the compensator change. Multiple chains, effective sample sizes, and convergence diagnostics are required. Section~S8 quantifies the bias of ordinary Hawkes maximum-likelihood fits applied to SO-Hawkes catalogues. Repeated long-record experiments with jointly fitted memory and external forcing, confidence intervals, and held-out predictive tests are essential for generalized empirical claims.

\section{Applications and discriminating tests}
\subsection{Finance} For independent centered price increments with common variance $\sigma^2$, the expected quadratic variation is $\E[[P]_T]=\sigma^2\bar\lambda T$. Here $\mathcal A=\bar\lambda/\mu=\E[C]$ is the activity gain. In the baseline model the exogenous fraction of quadratic variation is $1/\mathcal A$, its sterile endogenous fraction is $\eta q$, and its fertile endogenous fraction is $(1-\eta)q$. If squared-return marks vary by type, the corresponding rate-weighted mean marks replace the common value. The standard deviation gain is $\sqrt{\mathcal A}$, while the variance gain is $\mathcal A$. For fixed absolute increments $\varepsilon$, $[P]_T=\varepsilon^2 N_T$, and $\Var([P]_T)/T\to\varepsilon^4\bar\lambda F_\infty$. Thus independent estimates of exogenous volatility, the response to identifiable news, and fluctuations of realized volatility provide a joint test of the model. The 2022 financial study \cite{SM:wehrli} motivates this extension by explicitly distinguishing intrinsic zero fertility from Poisson zero realized daughters. The fertile event fraction is $1/S$ and the fraction producing at least one direct daughter is $(1-\E[e^{-nW}])/S$. Along the high-productivity limit, the latter tends to zero while $q=n/S$ tends to one. Hence the apparent ability to terminate reactions and the endogenous contribution to volatility can increase simultaneously. Ordinary Hawkes calibrations of high-frequency price changes have produced branching ratios close to one \cite{SM:filimonov2012,SM:hardiman2013} and a debate on their statistical meaning \cite{SM:filimonov2015,SM:wheatley2019}; by Sec.~S8, such estimates are expected to track $q$ (likelihood) or $q_F$ (variance-based) rather than $r$. A direct check is whether the fitted model's implied $F_\infty=(1-\hat n)^{-2}$ and correlation time match the empirical ones, and whether the empirical $F_\infty$ falls below $\mathcal A^2$ estimated from news-identified exogenous events. A first empirical study could compare ordinary, iid random-fertility, and SO-Hawkes likelihoods on the original equity futures and foreign-exchange data, use held-out news windows, and test the spectral relation. Price-sign dependence, microstructure effects, time-varying forcing, and mark heterogeneity require explicit controls.

\subsection{Earthquakes} Seismicity offers a test of the temporal concentration of cascades by comparing a known fertile earthquake of productivity $K$ with an ordinary ETAS model \cite{SM:ogata} of reproduction $q$ and productivity $K/S$, matching stationary and immigrant rates and the direct delay and magnitude laws. The response, with $n$ replaced by the root productivity $K$ in its numerator, gives equal expected all-time descendants, $K/(1-r)=(K/S)/(1-q)$. Yet SO-Hawkes concentrates more of these descendants in the first few generations. For a finite positive $g(0^+)$, the initial mean aftershock rate is larger by $S$; for a subexponential Omori density, the asymptotic late rate is smaller by $1/S$ (Sec.~S5). For example, $n=3$, $r=0.75$ gives $S=3.25$: a greater initial burst and a weaker late tail at the same expected total aftershock yield. This explains how intense early aftershock sequences may arise while reproduction remains subcritical. Selecting a typical observed earthquake instead averages over sterile roots. The model also predicts zero inflation of direct-aftershock counts conditional on magnitude (Sec.~S5). Distinguishing ancestral from collateral events, and specifying how roots are selected, is therefore essential. Test joint predictions for zero inflation, early activity and late compensation in realistic fault geometries and with short-term completeness corrections; compare with ETAS calibrated under flexible productivity and time-varying branching \cite{SM:helm,SM:transient}. The Omori-kernel tests of Sec.~S8 show that an ordinary Omori-Hawkes fit returns branching ratios close to one, inflates the background rate and overestimates the Omori crossover time, which suggests the same biases for ETAS fits of catalogues with sterile aftershocks.

\subsection{Epidemics, biology, and social dynamics} Section~S10 lists documented cases. Directly recorded terminal infections, terminally differentiated cells, and observable reactions to information offer opportunities to measure both progeny counts and their reproductive subset. In social and emotional cascades, attention limits, willingness to transmit, and the distinction between reception and retransmission motivate effective terminal states. An empirical design records the response and onward propagation in the same channel, including recipient reactions and the timing of any subsequent transmission. Varying seed productivity, exposure, or the availability of reproductive recipients at approximately fixed $r$ tests the predicted independent increase in size, extreme duration, and fluctuations. Cross-domain agreement would strengthen the physical interpretation of the high-productivity regime.

\subsection{Neuronal avalanches} See Sec.~S8 for the discrete-time
estimators: descendant-counting branching parameters
\cite{SM:beggs} return $q$ (all events) or $n$ (avalanche seeds), and
lagged-regression estimators \cite{SM:wilting} return $r$.

\section{Apparent branching ratios and maximum-likelihood tests}
\subsection{Mean-based estimators} A fertile-rooted cluster
contains on average $1/(1-r)$ fertile events, each with $n$
direct daughters, and $\mathcal A=S/(1-r)$ events in total. The
mean number of direct offspring per event is therefore
$n/S=q$, identical to the endogenous fraction. Restricted to
avalanche seeds, which are fertile immigrants, the same count
returns $n$.

\subsection{Cumulant-matched estimators} By the End Matter of the
Letter, $\kappa_k(N_T)/(\bar\lambda T)\to(1-r)\E[C_n^k]/S$, which at
fixed $r$ and large $n$ behaves as $(1-r)n^{k-1}\E[X^k]$. For an
ordinary unmarked Hawkes process of branching ratio $q_k$, the
cluster is Borel with $\E[C^k]\simeq(2k-3)!!(1-q_k)^{-(2k-1)}$ as
$q_k\to1$, so the same ratio is $(2k-3)!!(1-q_k)^{-2(k-1)}$.
Matching gives
\begin{equation}
1-q_k\simeq n^{-1/2}\left[\frac{(2k-3)!!}{(1-r)\E[X^k]}\right]^{1/[2(k-1)]},
\end{equation}
which for $k=2$ reduces to $1-q_F=(1-r)/\sqrt{nm_2}$. Using the
exact law (S2) at $r=0.5$, $W=1$ and $n=10$ to $1000$, exact
moment matching gives log-log slopes $-0.493$ ($k=2$) and $-0.488$
($k=3$) of $1-q_k$ against $n$. Matching the avalanche-size cutoff [Eq.~(\ref{envelope})],
$2/(1-r_{\rm app})^2=C_*\simeq n/(r-1-\ln r)$, likewise gives
$1-r_{\rm app}=[2(r-1-\ln r)/n]^{1/2}\simeq(1-r)/\sqrt n$ as
$r\to1$.

\subsection{Likelihood estimators} For an intensity
$\lambda(t)=\mu+\alpha h(t)$, with $h$ built from the past events and
the kernel, the log likelihood
$\ln\mathcal L=\sum_i\ln\lambda(t_i)-\mu T-\alpha\int_0^Th\,\dd t$
satisfies
$\mu\partial_\mu\ln\mathcal L+\alpha\partial_\alpha\ln\mathcal L
=\sum_i\lambda(t_i)/\lambda(t_i)-\Lambda(T)=N_T-\Lambda(T)$, where
$\Lambda$ is the compensator. At an interior MLE both scores vanish,
so $\hat\mu T+\hat\alpha\int_0^Th\,\dd t=N_T$, and for normalized
kernels and long records $\hat\mu+\hat n\bar\lambda\simeq\bar\lambda$,
i.e., $1-\hat n\simeq\hat\mu/\bar\lambda$. An ordinary Hawkes fit can
keep $\hat n$ away from one only by assigning a finite fraction of
all events to Poisson immigration; since SO-Hawkes bursts are
strongly clustered, Poisson immigration is a poor description of
them and the fit instead raises $\hat n$.

\subsection{Numerical design} Catalogues were simulated from the
cluster representation with $W=1$, $r=0.5$, $\bar\lambda=2$ and
$\mu=\bar\lambda(1-r)/S$, for $n\in\{0.5,2,5,10,20,50,100\}$ and two
independent seeds each; $n=0.5$ ($\eta=0$) is the ordinary Hawkes
control. For exponential delays ($\nu=1$), $T=2\times10^5$ with a
prehistory of 40 delay units (about $4\times10^5$ events). The
fitted model is $\mu+\alpha\beta\sum_{t_i<t}e^{-\beta(t-t_i)}$, with
log-likelihood and gradient computed recursively and maximized
with L-BFGS-B from three starting points. For Omori delays,
$g(t)=\theta c^\theta(t+c)^{-1-\theta}$ is represented exactly as the
Laplace mixture
$\theta c^\theta\Gamma(1+\theta)^{-1}\int_0^\infty x^\theta e^{-xc}e^{-xt}\,\dd x$,
discretized on 64 log-spaced rates $x_k\in[10^{-6},10^2]$ and
renormalized to unit mass, with $\theta=0.5$, $c=1$,
$T=10^5$ and a prehistory of $10^5$ (about $2\times10^5$ events).
The same representation is used to simulate and to fit, so that the
fitted family, with free $(\mu,\alpha,\theta,c)$, contains the true
kernel. The response crossover time is
$t^*=[aA_\theta/(1-a)]^{1/\theta}$ (Sec.~S5), evaluated with $a=r$
for SO-Hawkes and $a=\hat n$ for the fit. Tables~\ref{tab:mle_exp}
and \ref{tab:mle_om} report means over the two seeds; seed-to-seed
differences in $\hat n$ are at most 0.0015 (exponential) and 0.016
(Omori).

\begin{table}[t]
\caption{Ordinary exponential Hawkes MLE on SO-Hawkes catalogues ($r=0.5$, $W=1$). $\hat\mu/\mu$: fitted over true fertile-immigrant rate; $\tau_{\rm fit}/\tau_c$: implied correlation time $1/[\hat\beta(1-\hat n)]$ over the true $1/(1-r)=2$; $(1-\hat n)^{-2}$: Fano factor implied by the fit; $F_\infty$: exact value, Eq.~(7) of the Letter. Means over two catalogues.}
\label{tab:mle_exp}
\begin{ruledtabular}
\begin{tabular}{rrrrrr}
$n$&$\hat n$&$\hat\mu/\mu$&$\tau_{\rm fit}/\tau_c$&$(1-\hat n)^{-2}$&$F_\infty$\\
0.5&0.496&1.01&1.00&3.94&4.00\\
2&0.737&1.32&1.20&14.4&10.6\\
5&0.871&1.43&1.81&60.1&22.8\\
10&0.933&1.40&2.74&223&42.9\\
20&0.965&1.43&4.07&806&83.0\\
50&0.984&1.57&6.44&4120&203\\
100&0.991&1.73&8.66&13200&403\\
\end{tabular}
\end{ruledtabular}
\end{table}
\begin{table}[t]
\caption{Ordinary Omori-Hawkes MLE on SO-Hawkes catalogues with Omori delays ($\theta=0.5$, $c=1$, $r=0.5$, $W=1$). $t^*_{\rm fit}/t^*$: fitted over true response crossover time. Other columns as in Table~\ref{tab:mle_exp}. Means over two catalogues.}
\label{tab:mle_om}
\begin{ruledtabular}
\begin{tabular}{rrrrrrr}
$n$&$\hat n$&$\hat\theta$&$\hat c$&$\hat\mu/\mu$&$t^*_{\rm fit}/t^*$&$(1-\hat n)^{-2}$\\
0.5&0.467&0.65&1.25&1.07&1.39&3.53\\
2&0.670&0.71&0.96&1.66&4.09&9.17\\
5&0.770&0.87&0.85&2.51&10.4&18.9\\
10&0.838&0.88&0.64&3.46&13.6&38.4\\
20&0.897&0.77&0.43&4.21&13.6&94.7\\
50&0.948&0.58&0.20&5.41&34.0&364\\
100&0.969&0.50&0.12&6.72&128&1030\\
\end{tabular}
\end{ruledtabular}
\end{table}

\begin{figure}[t]
\includegraphics[width=\columnwidth]{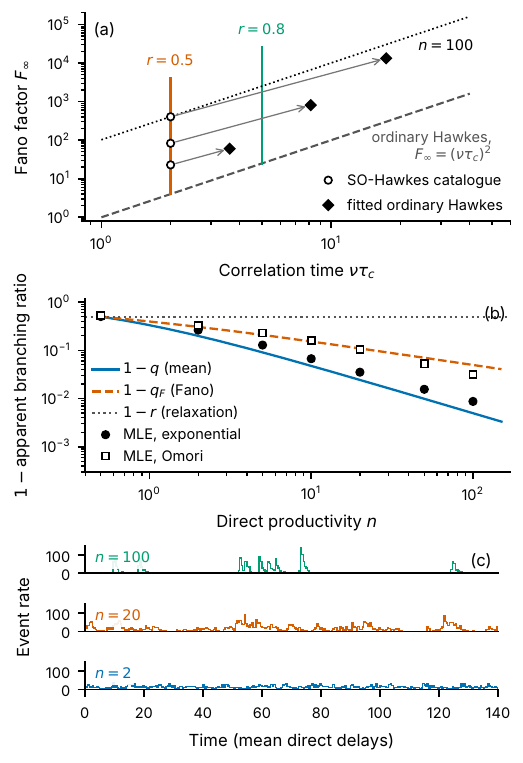}
\caption{Full version of Fig.~1 of the Letter. Fluctuations, apparent branching ratios and intermittency at fixed reproductive stability. (a) Fano factor $F_\infty$ [Eq.~(7) of the Letter, $W=1$] versus correlation time $\tau_c=1/[\nu(1-r)]$ for exponential delays. Dashed: ordinary unmarked Hawkes, $F_\infty=(\nu\tau_c)^2$. Solid: SO-Hawkes at $r=0.5$ and $0.8$ for $r\le n\le10^3$; dotted: $n=100$ as $r$ varies. Circles: simulated SO-Hawkes catalogues ($r=0.5$; $n=5,20,100$); arrows point to the ordinary exponential Hawkes models fitted to them by MLE, at their implied $\tau_c=1/[\hat\beta(1-\hat n)]$ and $F_\infty=(1-\hat n)^{-2}$. (b) Apparent branching ratios at $r=0.5$: $q$ [Eq.~(4) of the Letter], $q_F=1-F_\infty^{-1/2}$, $r$, and MLE estimates with exponential and Omori ($\theta=0.5$) kernels, averaged over two catalogues (Tables~\ref{tab:mle_exp} and \ref{tab:mle_om}). (c) Independent simulated event rates (counts divided by bin width $0.5$) for $n=2,20,100$, $r=0.35$ and mean rate $\bar\lambda=15$ per mean direct delay, with $\mu=\bar\lambda(1-r)/(1+n-r)$, unit-mean exponential delays and 60 units of prehistory; common vertical scale.}
\label{fig:regimefull}
\end{figure}

\subsection{Results} Figure~\ref{fig:regimefull}(b) compares these estimators with $q$, $q_F$ and $r$. With exponential kernels, $1-\hat n$ falls as
$n^{-0.90}$ between $n=5$ and $100$ (log-log slope $-0.901$), close
to the mean-based $1-q\propto n^{-1}$. The fitted model implies a
correlation time that grows with $n$, to $8.7$ times the true value
at $n=100$, and a Fano factor that exceeds the true one by a factor
of about 33. With Omori kernels, the fit inflates the immigrant rate
(up to $\hat\mu/\mu=6.7$), so that $1-\hat n$ falls more slowly
(slope $-0.675$), yet $\hat n$ still reaches $0.969$ at $n=100$, and
the implied crossover time exceeds the true one by factors of 10 to
130 for $n\geq5$. The Omori control at $n=r$ underestimates the
branching ratio ($0.467$ instead of $0.5$), a finite-window effect
of the long-memory fit, which makes the upward bias at large $n$ the
more striking.

\subsection{Discrete-time estimators (neuronal avalanches)} In a
discrete-time version, each fertile event at step $t$ produces at
step $t+1$ $\operatorname{Poisson}(r)$ fertile and
$\operatorname{Poisson}(s)$ sterile events. With activity
$A_t=F_t+S_t$ and filtration $\mathcal F_t$,
$\E[A_{t+k}\mid\mathcal F_t]=\text{const}+nr^{k-1}F_t$ for $k\geq1$,
so that $\operatorname{Cov}(A_{t+k},A_t)=nr^{k-1}\operatorname{Cov}(F_t,A_t)$.
The lagged regression coefficients are therefore
$b\,r^k$ with $b=n\operatorname{Cov}(F_t,A_t)/[r\Var(A_t)]$: a
multistep-regression estimator \cite{SM:wilting}, which fits
$b\,m^k$ precisely to remain insensitive to the prefactor, returns
$m=r$, the prefactor absorbing the non-normal first step. By
contrast, descendant-counting estimators \cite{SM:beggs} return $q$
over all events and $n$ from avalanche seeds.

\section{Extreme durations}
A long avalanche may suggest slow propagation, yet its duration
$D_n$, measured from immigrant to last event, is an extreme
statistic sensitive to the terminal population. Given the fertile
tree with maximum time $t_{\max}$, for $T\ge t_{\max}$,
\begin{equation}
\Pp(D_n\le T\mid\mathcal T_F)=
\exp\left[-(n-r)\sum_iW_i\overline G(T-t_i)\right].
\end{equation}
For direct-delay survival $\overline G(t)\sim bt^{-\theta}$, with
$b,\theta>0$, take $T=(nb)^{1/\theta}x$: each factor
$(n-r)\overline G(T-t_i)$ tends to $x^{-\theta}$, and the finite tree
and bounded convergence give
\begin{equation}
\Pp\!\left(\frac{D_n}{(nb)^{1/\theta}}\le x\right)
\longrightarrow L(x^{-\theta}),\qquad x>0,
\label{duration}
\end{equation}
with $L$ the Laplace transform of $X$ [Eq.~(\ref{lapS})]. It
generates a mixture of Fr\'echet distributions with shape $\theta$
and random scale $X^{1/\theta}$, coupling extreme waiting times to
fertile genealogy fluctuations. Duration quantiles thus grow as
$n^{1/\theta}$ [Fig.~\ref{fig:avalanche}(b)], while the normalized
response remains invariant. If $\overline G(t)=e^{-\nu t}$ and
$T=(\ln n+y)/\nu$, the limiting cumulative probability is
\begin{equation}
\E\left[\exp(-e^{-y}Y)\right],\qquad
Y=\sum_iW_i e^{\nu t_i},
\end{equation}
with $Y$ finite almost surely. The Gumbel mixture yields
logarithmic duration-quantile growth, $D_n\sim\ln(n)/\nu$, even if
moments of $Y$ diverge. Prolific terminal production thus decouples
extreme durations from bulk relaxation and preserves the
macroscopic count limit.

\section{Documented sterile offspring across fields}
Table~\ref{tab:fields} lists cases in which events demonstrably
produce observable offspring that do not propagate further at the
observation scale considered. They establish the existence of
terminal responses, not by themselves the large-$n$ regime of the
Letter, which further requires that fertile events produce many
such responses at a reproductive ratio well below one. Two caveats
apply. First, an observed event without offspring may be
structurally sterile or fertile with a Poisson zero; where
productivities are known, the zero-inflation test of Sec.~S5,
$\Pp(N^{\rm det}=0\mid K)\to\eta$ at large $K$, separates the two.
Second, sterility is relative to a channel and an observation scale
(Sec.~S4).

Nuclear chain reactions are the closest physical analogue. Each
neutron induces fission with some probability and is otherwise
captured or leaks out, so the mean offspring matrix of the Letter
applies with $n$ the mean fission multiplicity and $r$ the
multiplication factor. Since $n$ is only of order 2 to 3, the
large-$n$ regime is absent, but reactor-noise methods, which infer
the multiplication and the dispersion of the multiplicity from the
variance-to-mean ratio of detector counts
\cite{SM:feynman1956,SM:pazsit2008}, are the counterpart of Eqs.~(7) and
(13) of the Letter: the excess variance-to-mean ratio is
proportional to the second factorial moment of the multiplicity and
diverges as the multiplication factor approaches one, as the
collateral term of Eq.~(7). In seismology, the large variability of aftershock
productivity, low for instance for deep earthquakes in warm slabs
\cite{SM:dascher,SM:wiens1996}, and the overdispersion of directly
triggered aftershock numbers \cite{SM:marsan2017} document
heterogeneous fertility, not sterile offspring: an earthquake with
few aftershocks is a weak parent, whereas the large-$n$ regime
predicts abundant direct aftershocks with weak secondary
triggering, i.e., intense, front-loaded sequences (Sec.~S7). For
seismology, finance and neuroscience we found no direct
demonstration of structurally sterile offspring; there, the
early/late aftershock-rate contrast and zero-inflation test of
Secs.~S5 and S7 and the estimator contrasts of Sec.~S8 are proposed
tests.

\begin{table*}[t]
\caption{Documented sterile (terminal) offspring. ``Fertile event'' and ``sterile offspring'' give the mapping to SO-Hawkes; ``evidence'' paraphrases what the cited studies report.}
\label{tab:fields}
\begin{ruledtabular}
\begin{tabular}{p{0.12\textwidth}p{0.13\textwidth}p{0.15\textwidth}p{0.39\textwidth}p{0.08\textwidth}}
Field & Fertile event & Sterile offspring & Evidence & Refs.\\ \hline
Vector-borne infection & infected bird & infected horse & horses experimentally infected with West Nile virus developed low, brief viremia; mosquitoes fed on them were not infected (dead-end host) & \cite{SM:bunning2002}\\
Tick-borne infection & infected rodent reservoir & infected human & humans are incidental dead-end hosts of Lyme disease spirochaetes & \cite{SM:radolf2012}\\
Directly transmitted infection & transmitting case & case without secondary infections & 70.7\% of SARS-CoV-2 index cases with traced and tested contacts infected none of them, and about 5\% of cases caused 80\% of infections; broad individual heterogeneity of infectiousness & \cite{SM:laxminarayan2020,SM:lloyd}\\
Virus replication & productively infected cell & non-infectious virion & particle-to-infectious-unit ratios range from below 10 to millions; most influenza A virions fail to express at least one essential viral protein & \cite{SM:klasse2015,SM:brooke2013}\\
Cell lineages & cycling progenitor & post-mitotic, differentiating daughter & epidermal progenitor divisions yield two, one or no cycling daughters; stochastic branching of hemopoietic progenitors & \cite{SM:clayton2007,SM:kurnit}\\
Social insects & reproductive & worker & workers forgo reproduction, an altruism enforced by policing & \cite{SM:wenseleers2006}\\
Nuclear chain reactions & neutron inducing fission & captured or leaking neutron & multiplicity dispersion and multiplication inferred from count fluctuations & \cite{SM:feynman1956,SM:pazsit2008}\\
Online diffusion & reshared item & adoption that is not reshared & the vast majority of cascades end within one step of their seed & \cite{SM:goel2012,SM:goel}\\
Population ecology & individual in a source habitat & offspring dispersing into a sink & sink populations, below replacement, persist only through immigration & \cite{SM:pulliam1988}\\
Seismicity & productive earthquake (hypothesized) & aftershock unable to trigger (hypothesized) & no direct demonstration; productivity varies a hundredfold among comparable mainshocks and is low for deep earthquakes in warm slabs, and numbers of directly triggered aftershocks are overdispersed (lognormal, coefficient of variation $\approx1$): heterogeneous fertility, not proof of sterile aftershocks; tests in Secs.~S5 and S7 & \cite{SM:dascher,SM:wiens1996,SM:marsan2017}\\
Finance & --- & --- & no direct demonstration found; information absorption hypothesized & \cite{SM:wehrli}\\
Neuroscience & --- & --- & no direct demonstration found; estimator contrast proposed (Sec.~S8) & ---\\
\end{tabular}
\end{ruledtabular}
\end{table*}

\clearpage
\section*{References for Supplemental Material}
\makeatletter
\let\SM@original@label\label
\def\label#1{%
  \def\SM@labelarg{#1}\def\SM@lastbib{LastBibItem}%
  \ifx\SM@labelarg\SM@lastbib
    \SM@original@label{LastSupplementBibItem}%
  \else
    \SM@original@label{#1}%
  \fi
}
\makeatother

\makeatletter
\let\label\SM@original@label
\makeatother

\begin{thebibliography}{99}

%

\bibitem{sornette2006}
D. Sornette,
\textit{Critical Phenomena in Natural Sciences:
Chaos, Fractals, Selforganization and Disorder:
Concepts and Tools}, 2nd ed.
(Springer, Berlin, Heidelberg, 2006).

\bibitem{sethna2001}
J. P. Sethna, K. A. Dahmen, and C. R. Myers,
Crackling noise,
\href{https://doi.org/10.1038/35065675}
{Nature \textbf{410}, 242--250 (2001)}.

%

\bibitem{munoz2018}
M. A. Mu\~noz,
Colloquium: Criticality and dynamical scaling in living systems,
\href{https://doi.org/10.1103/RevModPhys.90.031001}
{Rev. Mod. Phys. \textbf{90}, 031001 (2018)}.

%

\bibitem{scheffer2012}
M. Scheffer, S. R. Carpenter, T. M. Lenton, J. Bascompte,
W. Brock, V. Dakos, J. van de Koppel, I. A. van de Leemput,
S. A. Levin, E. H. van Nes, M. Pascual, and J. Vandermeer,
Anticipating critical transitions,
\href{https://doi.org/10.1126/science.1225244}
{Science \textbf{338}, 344--348 (2012)}.

\bibitem{scheffer2009}
M. Scheffer, J. Bascompte, W. A. Brock, V. Brovkin,
S. R. Carpenter, V. Dakos, H. Held, E. H. van Nes,
M. Rietkerk, and G. Sugihara,
Early-warning signals for critical transitions,
\href{https://doi.org/10.1038/nature08227}
{Nature \textbf{461}, 53--59 (2009)}.

\bibitem{bak} P. Bak, C. Tang, and K. Wiesenfeld, Self-organized criticality: An explanation of the $1/f$ noise, \href{https://doi.org/10.1103/PhysRevLett.59.381}{Phys. Rev. Lett. \textbf{59}, 381 (1987)}.

\bibitem{sornette1995}
D. Sornette, A. Johansen, and I. Dornic,
Mapping self-organized criticality onto criticality,
\href{https://doi.org/10.1051/jp1:1995129}
{J. Phys. I France \textbf{5}, 325--335 (1995)}.

%

%

%

\bibitem{watkins2016}
N. W. Watkins, G. Pruessner, S. C. Chapman,
N. B. Crosby, and H. J. Jensen,
25 years of self-organized criticality:
Concepts and controversies,
\href{https://doi.org/10.1007/s11214-015-0155-x}
{Space Sci. Rev. \textbf{198}, 3--44 (2016)}.

\bibitem{buendia2020}
V. Buend\'ia, S. di Santo, J. A. Bonachela,
and M. A. Mu\~noz,
Feedback mechanisms for self-organization to the
edge of a phase transition,
\href{https://doi.org/10.3389/fphy.2020.00333}
{Front. Phys. \textbf{8}, 333 (2020)}.

\bibitem{trefethen1993}
L. N. Trefethen, A. E. Trefethen, S. C. Reddy,
and T. A. Driscoll,
Hydrodynamic stability without eigenvalues,
\href{https://doi.org/10.1126/science.261.5121.578}
{Science \textbf{261}, 578--584 (1993)}.

\bibitem{farrell1993}
B. F. Farrell and P. J. Ioannou,
Stochastic forcing of the linearized Navier--Stokes equations,
\href{https://doi.org/10.1063/1.858894}
{Phys. Fluids A \textbf{5}, 2600--2609 (1993)}.

%

\bibitem{trefethenembreE2005}
L. N. Trefethen and M. Embree,
\textit{Spectra and Pseudospectra:
The Behavior of Nonnormal Matrices and Operators}
(Princeton University Press, Princeton, NJ, 2005).

%

\bibitem{asllani2018}
M. Asllani, R. Lambiotte, and T. Carletti,
Structure and dynamical behavior of non-normal networks,
\href{https://doi.org/10.1126/sciadv.aau9403}
{Sci. Adv. \textbf{4}, eaau9403 (2018)}.

\bibitem{pseudobif} V. Troude, S. C. Lera, K. Wu, and D. Sornette, Pseudo-bifurcations in stochastic non-normal systems and the limits of early-warning signals, \href{https://doi.org/10.1038/s42005-026-02703-7}{Commun. Phys. \textbf{9}, 289 (2026)}.

\bibitem{phase} V. Troude and D. Sornette, Phase transitions without instability from non-normal dynamics, \href{https://doi.org/10.1038/s42005-026-02772-8}{Commun. Phys. \textbf{9}, 331 (2026)}.

\bibitem{transient} D. Sornette, Transient supercriticality in Hawkes processes: Detection, identifiability, and apparent criticality, \href{https://arxiv.org/abs/2610.35159}{arXiv:2610.35159 (2026)}.

\bibitem{hardiman2013} S. J. Hardiman, N. Bercot, and J.-P. Bouchaud, Critical reflexivity in financial markets: a Hawkes process analysis, \href{https://doi.org/10.1140/epjb/e2013-40107-3}{Eur. Phys. J. B \textbf{86}, 442 (2013)}.

\bibitem{filimonov2012} V. Filimonov and D. Sornette, Quantifying reflexivity in financial markets: Toward a prediction of flash crashes, \href{https://doi.org/10.1103/PhysRevE.85.056108}{Phys. Rev. E \textbf{85}, 056108 (2012)}.

\bibitem{filimonov2015} V. Filimonov and D. Sornette, Apparent criticality and calibration issues in the Hawkes self-excited point process model: application to high-frequency financial data, \href{https://doi.org/10.1080/14697688.2015.1032544}{Quant. Finance \textbf{15}, 1293 (2015)}.

\bibitem{wheatley2019} S. Wheatley, A. Wehrli, and D. Sornette, The endo--exo problem in high frequency financial price fluctuations and rejecting criticality, \href{https://doi.org/10.1080/14697688.2018.1550266}{Quant. Finance \textbf{19}, 1165 (2019)}.

\bibitem{jaisson} T. Jaisson and M. Rosenbaum, Limit theorems for nearly unstable Hawkes processes, \href{https://arxiv.org/abs/1310.2033}{Ann. Appl. Probab. \textbf{25}, 600 (2015)}.

\bibitem{rough} T. Jaisson and M. Rosenbaum, Rough fractional diffusions as scaling limits of nearly unstable heavy tailed Hawkes processes, \href{https://arxiv.org/abs/1504.03100}{Ann. Appl. Probab. \textbf{26}, 2860 (2016)}.


\bibitem{bunning2002} M. L. Bunning, R. A. Bowen, C. B. Cropp, K. G. Sullivan, B. S. Davis, N. Komar, M. S. Godsey, D. Baker, D. L. Hettler, D. A. Holmes, B. J. Biggerstaff, and C. J. Mitchell, Experimental infection of horses with West Nile virus, \href{https://doi.org/10.3201/eid0804.010239}{Emerg. Infect. Dis. \textbf{8}, 380 (2002)}.

%

\bibitem{laxminarayan2020} R. Laxminarayan, B. Wahl, S. R. Dudala, K. Gopal, C. Mohan B, S. Neelima, K. S. Jawahar Reddy, J. Radhakrishnan, and J. A. Lewnard, Epidemiology and transmission dynamics of COVID-19 in two Indian states, \href{https://doi.org/10.1126/science.abd7672}{Science \textbf{370}, 691 (2020)}.

%

\bibitem{klasse2015} P. J. Klasse, Molecular determinants of the ratio of inert to infectious virus particles, \href{https://doi.org/10.1016/bs.pmbts.2014.10.012}{Prog. Mol. Biol. Transl. Sci. \textbf{129}, 285 (2015)}.

%

%

\bibitem{clayton2007} E. Clayton, D. P. Doup\'e, A. M. Klein, D. J. Winton, B. D. Simons, and P. H. Jones, A single type of progenitor cell maintains normal epidermis, \href{https://doi.org/10.1038/nature05574}{Nature \textbf{446}, 185 (2007)}.

\bibitem{wenseleers2006} T. Wenseleers and F. L. W. Ratnieks, Enforced altruism in insect societies, \href{https://doi.org/10.1038/444050a}{Nature \textbf{444}, 50 (2006)}.

\bibitem{feynman1956} R. P. Feynman, F. de Hoffmann, and R. Serber, Dispersion of the neutron emission in U-235 fission, \href{https://doi.org/10.1016/0891-3919(56)90042-0}{J. Nucl. Energy \textbf{3}, 64 (1956)}.

%

\bibitem{goel2012} S. Goel, D. J. Watts, and D. G. Goldstein, The structure of online diffusion networks, in \textit{Proceedings of the 13th ACM Conference on Electronic Commerce (EC'12)} (ACM, New York, 2012), pp. 623--638, \href{https://doi.org/10.1145/2229012.2229058}{doi:10.1145/2229012.2229058}.

%



\bibitem{wehrli} A. Wehrli and D. Sornette, The excess volatility puzzle explained by financial noise amplification from endogenous feedbacks, \href{https://doi.org/10.1038/s41598-022-20879-0}{Sci. Rep. \textbf{12}, 18895 (2022)}.

\bibitem{dascher} K. Dascher-Cousineau, E. E. Brodsky, T. Lay, and T. H. W. Goebel, What controls variations in aftershock productivity?, \href{https://doi.org/10.1029/2019JB018111}{J. Geophys. Res. Solid Earth \textbf{125}, e2019JB018111 (2020)}.

\bibitem{hawkes} A. G. Hawkes, Spectra of some self-exciting and mutually exciting point processes, \href{https://doi.org/10.1093/biomet/58.1.83}{Biometrika \textbf{58}, 83 (1971)}.

\bibitem{hawkes_oakes} A. G. Hawkes and D. Oakes, A cluster process representation of a self-exciting process, \href{https://doi.org/10.2307/3212693}{J. Appl. Probab. \textbf{11}, 493 (1974)}.

\bibitem{bremaud} P. Br\'emaud and L. Massouli\'e, Power spectra of general shot noises and Hawkes point processes with a random excitation, \href{https://doi.org/10.1239/aap/1019160957}{Adv. Appl. Probab. \textbf{34}, 205 (2002)}.

\bibitem{harris1963} T. E. Harris, \textit{The Theory of Branching Processes} (Springer, Berlin, 1963).

\bibitem{critical} D. Sornette, Critical Hawkes processes with random fertilities: Stationarity in law beyond infinite mean activity, \href{https://doi.org/10.1103/cqvj-df58}{Phys. Rev. E \textbf{114}, 054113 (2026)}.

\bibitem{henrici1962} P. Henrici, Bounds for iterates, inverses, spectral variation and fields of values of non-normal matrices, \href{https://doi.org/10.1007/BF01386294}{Numer. Math. \textbf{4}, 24 (1962)}.

\bibitem{neyman1958} J. Neyman and E. L. Scott, Statistical approach to problems of cosmology, \href{https://doi.org/10.1111/j.2517-6161.1958.tb00272.x}{J. R. Stat. Soc. B \textbf{20}, 1 (1958)}.

\bibitem{helm} A. Helmstetter and D. Sornette, Subcritical and supercritical regimes in epidemic models of earthquake aftershocks, \href{https://doi.org/10.1029/2001JB001580}{J. Geophys. Res. \textbf{107}, 2237 (2002)}.

%

\bibitem{ogata1988}
Y.~Ogata,
Statistical models for earthquake occurrences and
residual analysis for point processes,
J. Am. Stat. Assoc. \textbf{83}, 9--27 (1988).

\bibitem{beggs2003} J. M. Beggs and D. Plenz, Neuronal avalanches in neocortical circuits, \href{https://doi.org/10.1523/JNEUROSCI.23-35-11167.2003}{J. Neurosci. \textbf{23}, 11167 (2003)}.

\bibitem{wilting2018} J. Wilting and V. Priesemann, Inferring collective dynamical states from widely unobserved systems, \href{https://doi.org/10.1038/s41467-018-04725-4}{Nat. Commun. \textbf{9}, 2325 (2018)}.

\end{thebibliography}

\begin{thebibliography}{99}

\bibitem{SM:hawkes} A. G. Hawkes, \href{https://doi.org/10.1093/biomet/58.1.83}{Biometrika \textbf{58}, 83 (1971)}.

\bibitem{SM:oakes} A. G. Hawkes and D. Oakes, \href{https://doi.org/10.2307/3212693}{J. Appl. Probab. \textbf{11}, 493 (1974)}.

\bibitem{SM:bremaud} P. Br\'emaud and L. Massouli\'e, \href{https://doi.org/10.1239/aap/1019160957}{Adv. Appl. Probab. \textbf{34}, 205 (2002)}.

\bibitem{SM:dwass} M. Dwass, \href{https://doi.org/10.2307/3212112}{J. Appl. Probab. \textbf{6}, 682 (1969)}.

\bibitem{SM:neymanscott} J. Neyman and E. L. Scott, \href{https://doi.org/10.1111/j.2517-6161.1958.tb00272.x}{J. R. Stat. Soc. B \textbf{20}, 1 (1958)}.

\bibitem{SM:henrici} P. Henrici, \href{https://doi.org/10.1007/BF01386294}{Numer. Math. \textbf{4}, 24 (1962)}.

\bibitem{SM:saichev} A. I. Saichev, A. Helmstetter, and D. Sornette, Power-law distributions of offspring and generation numbers in branching models of earthquake triggering, \href{https://doi.org/10.1007/s00024-004-2663-6}{Pure Appl. Geophys. \textbf{162}, 1113 (2005)}; \href{https://arxiv.org/abs/cond-mat/0305007}{arXiv:cond-mat/0305007}.

\bibitem{SM:helm} A. Helmstetter and D. Sornette, \href{https://doi.org/10.1029/2001JB001580}{J. Geophys. Res. \textbf{107}, 2237 (2002)}.

\bibitem{SM:wehrli} A. Wehrli and D. Sornette, \href{https://doi.org/10.1038/s41598-022-20879-0}{Sci. Rep. \textbf{12}, 18895 (2022)}.

\bibitem{SM:filimonov2012} V. Filimonov and D. Sornette, \href{https://doi.org/10.1103/PhysRevE.85.056108}{Phys. Rev. E \textbf{85}, 056108 (2012)}.

\bibitem{SM:hardiman2013} S. J. Hardiman, N. Bercot, and J.-P. Bouchaud, \href{https://doi.org/10.1140/epjb/e2013-40107-3}{Eur. Phys. J. B \textbf{86}, 442 (2013)}.

\bibitem{SM:filimonov2015} V. Filimonov and D. Sornette, \href{https://doi.org/10.1080/14697688.2015.1032544}{Quant. Finance \textbf{15}, 1293 (2015)}.

\bibitem{SM:wheatley2019} S. Wheatley, A. Wehrli, and D. Sornette, \href{https://doi.org/10.1080/14697688.2018.1550266}{Quant. Finance \textbf{19}, 1165 (2019)}.

\bibitem{SM:ogata} Y. Ogata, J. Am. Stat. Assoc. \textbf{83}, 9 (1988).

\bibitem{SM:beggs} J. M. Beggs and D. Plenz, \href{https://doi.org/10.1523/JNEUROSCI.23-35-11167.2003}{J. Neurosci. \textbf{23}, 11167 (2003)}.

\bibitem{SM:wilting} J. Wilting and V. Priesemann, \href{https://doi.org/10.1038/s41467-018-04725-4}{Nat. Commun. \textbf{9}, 2325 (2018)}.

\bibitem{SM:transient} D. Sornette, \href{https://arxiv.org/abs/2610.35159}{arXiv:2610.35159 (2026)}.

\bibitem{SM:bunning2002} M. L. Bunning, R. A. Bowen, C. B. Cropp, K. G. Sullivan, B. S. Davis, N. Komar, M. S. Godsey, D. Baker, D. L. Hettler, D. A. Holmes, B. J. Biggerstaff, and C. J. Mitchell, \href{https://doi.org/10.3201/eid0804.010239}{Emerg. Infect. Dis. \textbf{8}, 380 (2002)}.

\bibitem{SM:radolf2012} J. D. Radolf, M. J. Caimano, B. Stevenson, and L. T. Hu, \href{https://doi.org/10.1038/nrmicro2714}{Nat. Rev. Microbiol. \textbf{10}, 87 (2012)}.

\bibitem{SM:laxminarayan2020} R. Laxminarayan \textit{et al.}, \href{https://doi.org/10.1126/science.abd7672}{Science \textbf{370}, 691 (2020)}.

\bibitem{SM:lloyd} J. O. Lloyd-Smith, S. J. Schreiber, P. E. Kopp, and W. M. Getz, \href{https://doi.org/10.1038/nature04153}{Nature \textbf{438}, 355 (2005)}.

\bibitem{SM:klasse2015} P. J. Klasse, \href{https://doi.org/10.1016/bs.pmbts.2014.10.012}{Prog. Mol. Biol. Transl. Sci. \textbf{129}, 285 (2015)}.

\bibitem{SM:brooke2013} C. B. Brooke, W. L. Ince, J. Wrammert, R. Ahmed, P. C. Wilson, J. R. Bennink, and J. W. Yewdell, \href{https://doi.org/10.1128/JVI.02284-12}{J. Virol. \textbf{87}, 3155 (2013)}; correction, \href{https://doi.org/10.1128/jvi.01308-13}{doi:10.1128/jvi.01308-13}.

\bibitem{SM:clayton2007} E. Clayton, D. P. Doup\'e, A. M. Klein, D. J. Winton, B. D. Simons, and P. H. Jones, \href{https://doi.org/10.1038/nature05574}{Nature \textbf{446}, 185 (2007)}.

\bibitem{SM:kurnit} D. M. Kurnit, S. Matthysse, T. Papayannopoulou, and G. Stamatoyannopoulos, \href{https://doi.org/10.1002/jcp.1041230110}{J. Cell. Physiol. \textbf{123}, 55 (1985)}.

\bibitem{SM:wenseleers2006} T. Wenseleers and F. L. W. Ratnieks, \href{https://doi.org/10.1038/444050a}{Nature \textbf{444}, 50 (2006)}.

\bibitem{SM:feynman1956} R. P. Feynman, F. de Hoffmann, and R. Serber, \href{https://doi.org/10.1016/0891-3919(56)90042-0}{J. Nucl. Energy \textbf{3}, 64 (1956)}.

\bibitem{SM:pazsit2008} I. P\'azsit and L. P\'al, \textit{Neutron Fluctuations: A Treatise on the Physics of Branching Processes} (Elsevier, Amsterdam, 2008).

\bibitem{SM:goel2012} S. Goel, D. J. Watts, and D. G. Goldstein, in \textit{Proceedings of the 13th ACM Conference on Electronic Commerce} (ACM, New York, 2012), pp. 623--638, \href{https://doi.org/10.1145/2229012.2229058}{doi:10.1145/2229012.2229058}.

\bibitem{SM:goel} S. Goel, A. Anderson, J. Hofman, and D. J. Watts, \href{https://doi.org/10.1287/mnsc.2015.2158}{Manage. Sci. \textbf{62}, 180 (2016)}.

\bibitem{SM:pulliam1988} H. R. Pulliam, \href{https://doi.org/10.1086/284880}{Am. Nat. \textbf{132}, 652 (1988)}.

\bibitem{SM:dascher} K. Dascher-Cousineau, E. E. Brodsky, T. Lay, and T. H. W. Goebel, \href{https://doi.org/10.1029/2019JB018111}{J. Geophys. Res. Solid Earth \textbf{125}, e2019JB018111 (2020)}.

\bibitem{SM:wiens1996} D. A. Wiens and H. J. Gilbert, \href{https://doi.org/10.1038/384153a0}{Nature \textbf{384}, 153 (1996)}.

\bibitem{SM:marsan2017} D. Marsan and A. Helmstetter, \href{https://doi.org/10.1002/2016JB013807}{J. Geophys. Res. Solid Earth \textbf{122}, 5544 (2017)}.

\end{thebibliography}
\end{document}